\RequirePackage{fix-cm}
\documentclass[12pt]{article}

\usepackage{amsmath,amssymb,amsthm,mathtools,booktabs}
\usepackage{graphicx}
\usepackage{natbib}
\usepackage{authblk}
\usepackage[margin=1.25in]{geometry}
\usepackage{setspace}
\SetSinglespace{1.241}
\usepackage{pdflscape}
\usepackage[font=small]{caption}
\renewcommand{\footnotesize}{\fontsize{11}{13.6}\selectfont}
\usepackage{color}
\usepackage{hyperref}
\hypersetup{
    colorlinks=true,
    linkcolor=black,
    citecolor=black,
    filecolor=black,
    urlcolor=black,
}

\newtheorem{theorem}{Theorem}
\newtheorem{proposition}{Proposition}

\newtheorem{corollary}{Corollary}
\newtheorem{assumption}{Assumption}

\theoremstyle{definition}

\newtheorem{remark}{Remark}
\newtheorem{example}{Example}

\DeclareMathOperator*{\argmin}{arg\,min}

\renewcommand{\hat}{\widehat}
\makeatletter
\renewcommand{\@maketitle}{\begin{center}{\Large\bfseries\@title\par}\vspace{0.5em}{\small\@author\par}\end{center}}
\makeatother

\begin{document}

\title{\bf Geodesic Synthetic Control: Augmentation and Difference-in-Differences}
\author[1,*]{Daisuke Kurisu}
\author[2,*]{Yidong Zhou}
\author[3,$^{\dagger}$]{Taisuke Otsu}
\author[4]{Hans-Georg M\"uller}
\affil[1]{Faculty of Economics, The University of Tokyo, Japan}
\affil[2]{School of Statistics, University of Minnesota, USA}
\affil[3]{Department of Economics, London School of Economics, UK}
\affil[4]{Department of Statistics, University of California, Davis, USA}
\maketitle
\renewcommand*{\thefootnote}{\fnsymbol{footnote}}
\footnotetext[1]{The first two authors contributed equally to this work and are listed alphabetically.}
\footnotetext[2]{Corresponding author: t.otsu@lse.ac.uk.}

\begin{abstract}
In comparative case studies, augmented synthetic control and synthetic difference-in-differences address imperfect pre-treatment fit through regression adjustment and weighted temporal comparisons. However, their reliance on additive corrections limits their applicability to random object outcomes such as distributions and covariance matrices. We extend these approaches to uniquely geodesic spaces by using geodesic transports to carry regression discrepancies and temporal changes to new starting outcomes while respecting the outcome constraints. The resulting augmented geodesic synthetic control (AGSC) combines unit weighting with outcome regression, whereas geodesic synthetic difference-in-differences (GSDID) combines unit and time weighting. We establish identification of the GSDID counterfactual under either a synthetic control-type condition or geodesic parallel trends. Prediction-error bounds for both methods separate population bias, stochastic perturbations and estimation errors, and yield conditions for consistency. Simulations with symmetric positive-definite matrices show gains under level imbalance and heterogeneous trends, while AGSC improves on regression alone when a latent trend loading is omitted. An application to Russian age-at-death distributions following the Soviet Union's collapse reveals larger shifts toward younger ages for males than for females, with changes in distributional shape beyond a common location shift. The methods support policy comparisons that retain distributional and geometric information beyond scalar summaries.
\end{abstract}

\noindent\textbf{Keywords:} Causal inference; synthetic control; difference-in-differences; random objects; geodesic transport.

\section{Introduction} \label{sec:intro}

Synthetic control methods have become widely used for causal inference in comparative case studies since the seminal work of \citet{AbGa03} and \citet{AbDiHa10}; see also \citet{abad:21} for a review. The basic idea is to construct a weighted combination of control units that closely matches the pre-treatment outcomes of the treated unit and use it to predict the untreated counterfactual after treatment. Most existing synthetic control methods are designed for outcomes in Euclidean spaces. However, outcomes in many applications are random objects, such as distributions \citep{mull:16:1,pana:20}, compositions \citep{scea:11}, networks \citep{mull:22:11,seve:22}, and functional data \citep{hsin:15,mull:16:3}, for which the usual linear operations, such as addition, subtraction, and scalar multiplication, are generally not available. See \citet{mull:24} for an overview of metric statistics. To extend the scope of the synthetic control method, \citet{KurisuGSC} propose the geodesic synthetic control (GSC) method for such outcomes. Their approach replaces weighted averages by weighted Fr\'echet means and constructs synthetic controls using the geometry of the outcome space.

An important issue for synthetic control methods is imperfect pre-treatment fit; see \citet{FePi:21} and \citet{AbLh21}. When the treated unit cannot be closely approximated by a weighted combination of the control units, the resulting synthetic control may provide a poor approximation to the untreated counterfactual. Several approaches have been proposed to address this issue. \citet{BeFeRo21} propose an augmented synthetic control estimator that combines synthetic control weighting with an outcome model to correct for imperfect pre-treatment fit; see also \citet{ben:22} for staggered adoption. \citet{ArAtHiImWa21} propose synthetic difference-in-differences, which combines unit and time weighting and incorporates features of both synthetic control and difference-in-differences (DID). In this paper, we develop geodesic counterparts of these two approaches.

First, we propose an augmented geodesic synthetic control (AGSC) estimator. The basic idea is to combine GSC with an outcome regression model as in augmented synthetic control by \citet{BeFeRo21}. When the outcome is in a Euclidean space, the discrepancy between the outcome regression for the treated unit and its synthetic counterpart can be added directly to the synthetic control outcome. Such an additive correction is not available for random objects in general. Instead, we propose to employ geodesic transport to map the GSC outcome according to the discrepancy between the two outcome regressions. We show that this construction provides a bias correction for imperfect synthetic control fit. We also derive an error bound for the AGSC estimator that accounts for approximation error, stochastic perturbations, and estimation error in the outcome regression.

Second, we propose a geodesic synthetic difference-in-differences (GSDID) estimator. As in synthetic DID by \citet{ArAtHiImWa21}, GSDID combines unit weights with time weights to adjust for imperfect pre-treatment fit. In a Euclidean space, this adjustment relies on adding the estimated time change of the synthetic control to the pre-treatment outcome of the treated unit. To deal with random-object outcomes, we replace this additive adjustment by geodesic transport. We establish identification of the untreated counterfactual under either a synthetic control-type condition or a geodesic parallel trends condition. Thus, GSDID provides two alternative routes for identification. We also derive an error bound that allows for imperfect approximation of the unit and time weights and stochastic perturbations of the outcomes.

This paper is  related to the growing literature on causal inference for non-Euclidean outcomes. Existing contributions include methods for average treatment effects \citep{lin:23}, DID \citep{toro:24}, synthetic controls \citep{guns:23,GuHsLe24}, and regression discontinuity designs \citep{va:25}. We note that many of these studies focus on distributional outcomes. For more general random objects in geodesic metric spaces, \citet{kuri:24} develop geodesic average treatment effects, \citet{zhou:26} propose geodesic DID, \citet{KurisuRDD} develop geodesic regression discontinuity designs, and \citet{KurisuGSC} develop GSC. Our paper builds on this literature by developing augmentation and synthetic DID for GSC. In particular, GSDID differs from the geodesic DID method of \citet{zhou:26} in that it considers the synthetic control setting with a single treated unit and combines unit and time weighting.

We illustrate GSDID using annual period life-table age-at-death distributions in Russia around the time of the collapse of the Soviet Union. Using 16 European countries as controls, we estimate counterfactual distributions for 1992--1999, using 1970--1990 as the pre-treatment period. The estimated gaps indicate younger ages at death in Russia compared to its counterfactual, with larger discrepancies for males and at lower age quantiles. Annual estimates show the largest mean-age gaps in 1994, followed by partial recovery and renewed widening by 1999. Held-out pre-treatment comparisons show substantially smaller prediction errors than GSC, supporting the adjustment for persistent differences in mortality levels.

The remainder of the paper is organized as follows. Section \ref{sec:pre} introduces geodesic metric spaces and examples. Section \ref{sec:method} introduces AGSC and GSDID and establishes their identification properties, and Section \ref{sec:asy} studies their asymptotic properties. Section \ref{sec:sim} presents a simulation study and Section \ref{sec:ex} the empirical application, followed by conclusions in   Section \ref{sec:conclusion}. The appendix contains the proofs of the main results.

\section{Preliminaries on geodesic spaces}\label{sec:pre}

Let $(\mathcal M,d)$ be a separable metric space whose elements represent the random object outcomes of interest, such as vectors, functions, probability distributions, or matrices. The metric $d$ specifies how discrepancies between outcomes are measured.

For $\alpha,\beta\in\mathcal M$, a \textit{geodesic} from $\alpha$ to $\beta$ is a path $\gamma_{\alpha,\beta}:[0,1]\to\mathcal M$ with endpoints $\gamma_{\alpha,\beta}(0)=\alpha$ and $\gamma_{\alpha,\beta}(1)=\beta$ satisfying
\[d\{\gamma_{\alpha,\beta}(r),\gamma_{\alpha,\beta}(s)\}=|r-s|d(\alpha,\beta),\qquad r,s\in[0,1].\]
Thus, the path joins the two objects along a shortest route at constant speed. The space is \textit{uniquely geodesic} if this path exists and is unique for every pair of points; see \citet{bura:01}. We work in such spaces throughout. In Euclidean space, $\gamma_{\alpha,\beta}(s)=(1-s)\alpha+s\beta$, so a geodesic generalizes linear interpolation. In our causal constructions, the geodesic from an untreated counterfactual to a treated outcome represents the treatment effect: its ordered endpoints specify the contrast, and the distance between them measures its magnitude.

To average objects, we use the least-squares characterization of an ordinary mean. For $y_1,\ldots,y_n\in\mathcal M$ and weights $w_i\geq0$ with $\sum_{i=1}^n w_i=1$, the \textit{weighted Fr\'echet mean} is
\[\bar y_w=\argmin_{\nu\in\mathcal M}\sum_{i=1}^n w_i d^2(\nu,y_i),\]
whenever the minimizer exists and is unique. In Euclidean space, $\bar y_w=\sum_{i=1}^n w_i y_i$. For two objects $\alpha$ and $\beta$ with weights $1-s$ and $s$, the weighted Fr\'echet mean is $\gamma_{\alpha,\beta}(s)$. Weighted Fr\'echet means therefore extend geodesic interpolation to averages of several objects. Below, this construction is used to combine control outcomes, average outcomes over time, and aggregate regression predictions.

An adjustment requires applying a change between two outcomes at a different starting outcome. For Euclidean outcomes, the change from $\alpha$ to $\beta$ is $\beta-\alpha$, and applying it at $\omega$ gives $\omega+(\beta-\alpha)$. For example, in a DID construction, $\alpha$ and $\beta$ may describe a control's pre- and post-treatment outcomes, while $\omega$ is a treated unit's pre-treatment outcome. For general objects, we replace this translation by a specified \textit{geodesic transport map} $\Gamma_{\alpha,\beta}$, where $\Gamma_{\alpha,\beta}(\omega)$ provides the adjusted outcome \citep{zhu:23,zhou:26}.

\begin{assumption}[Geodesic transport] \label{asm:trans}
For any $\alpha, \beta \in \mathcal{M}$, there exists a \textit{geodesic transport map} $\Gamma_{\alpha,\beta}: \mathcal{M} \mapsto \mathcal{M}$ with the following property: $\Gamma_{\alpha,\beta}(\alpha)=\beta$ and for any $\omega \in \mathcal{M}$, there exists a unique point $\zeta \in \mathcal{M}$ such that $\Gamma_{\alpha, \beta}(\omega) = \zeta$.
\end{assumption}

Assumption~\ref{asm:trans} requires the specified operation to assign a unique adjusted outcome $\zeta$ in $\mathcal M$ for every starting outcome $\omega$. The condition $\Gamma_{\alpha,\beta}(\alpha)=\beta$ ensures that it reproduces the reference change when applied at its original starting point. The geodesic $\gamma_{\alpha,\beta}$ traces a path between the given endpoints $\alpha$ and $\beta$, while the transport map $\Gamma_{\alpha,\beta}$ determines the endpoint of an adjustment starting at $\omega$. The transport map is specified in addition to the metric and its unique geodesics. Explicit constructions for the example spaces in the following subsection are provided in Section~S.3 of the Supplementary Material of \citet{zhou:26}. AGSC uses transports to apply a regression adjustment to a synthetic control prediction, while GSDID uses transports to apply the synthetic control's time change to the treated unit's pre-treatment outcome.

\subsection{Examples}

Many outcomes of practical interest, including functions, probability distributions, covariance matrices, networks, and compositions, take values in uniquely geodesic spaces. These spaces admit transport maps satisfying Assumption~\ref{asm:trans} on the stated domains, allowing AGSC and GSDID to accommodate the diverse data types illustrated below.

\begin{example}[Euclidean and functional outcomes]
Standard economic outcomes, such as output and employment, are scalar or vector valued. Functional outcomes quantify entire economic profiles, such as government-bond yield curves indexed by maturity \citep{dieb:06}. A policy effect then may describe how borrowing costs change across maturities.

For $\mathcal M=\mathbb R^p$ with the Euclidean metric, geodesics, weighted Fr\'echet means and transports reduce to linear interpolation, weighted averages and translation. The same operations apply pointwise in the Hilbert space $L^2(\mathcal T)$ of square-integrable functions on a compact interval $\mathcal T$, equipped with the metric $d(f,g)=\|f-g\|_{L^2(\mathcal T)}$: here $\gamma_{f,g}(s)=(1-s)f+sg$, $\bar f_w=\sum_{i=1}^n w_i f_i$ and $\Gamma_{f,g}(h)=h+g-f$.
\end{example}

\begin{example}[Univariate probability distributions]
A region at a given date can be characterized by its income or wage distribution. Distributional policy evaluation allows effects to differ across quantiles and captures changes in inequality beyond an average effect \citep{AtIm06}. The age-at-death distributions in Section~\ref{sec:ex} provide another example of such outcomes.

Let $\mathcal W_2$ contain the probability distributions on $\mathbb R$ with finite second moments, and write $F_\mu$ and $F_\mu^{-1}$ for the cumulative distribution and quantile functions of $\mu$. The $2$-Wasserstein metric is $d_{\mathcal W}(\mu,\nu)=\|F_\mu^{-1}-F_\nu^{-1}\|_{L^2(0,1)}$. Geodesics interpolate quantiles, $F_{\gamma_{\mu,\nu}(s)}^{-1}=(1-s)F_\mu^{-1}+sF_\nu^{-1}$, and weighted Fr\'echet means satisfy $F_{\bar\mu_w}^{-1}=\sum_{i=1}^n w_iF_{\mu_i}^{-1}$ \citep{pana:20}.

For transports, consider the subclass supported on a common compact interval with continuous cumulative distribution functions that are strictly increasing on that interval. The map $T_{\alpha,\beta}=F_\beta^{-1}\circ F_\alpha$ assigns each outcome value its percentile under $\alpha$ and then the value at that percentile under $\beta$. Applying this transformation to a random variable with distribution $\omega$ gives
\[F_{\Gamma_{\alpha,\beta}(\omega)}^{-1}=F_\beta^{-1}\circ F_\alpha\circ F_\omega^{-1}.\]
This operation preserves the stated subclass and satisfies $\Gamma_{\alpha,\beta}(\alpha)=\beta$.
\end{example}

\begin{example}[Symmetric positive-definite matrices]
The covariance matrix of returns on a common set of assets records individual volatilities and cross-asset co-movement, both of which determine portfolio risk \citep{mark:52}. Treating the matrix as an outcome makes it possible to jointly study  an intervention's effects on volatility and diversification.

Nonsingular covariance matrices belong to the space $\mathrm{Sym}_m^+$ of $m\times m$ symmetric positive-definite matrices. Under the Log-Euclidean metric $d_{LE}(A,B)=\|\log A-\log B\|_F$ \citep{arsi:07}, where $\|\cdot\|_F$ is the Frobenius norm, the matrix logarithm maps this space onto the vector space of symmetric matrices. Interpolation and averaging in these coordinates give $\gamma_{A,B}(s)=\exp\{(1-s)\log A+s\log B\}$ and $\bar A_w=\exp\{\sum_{i=1}^n w_i\log A_i\}$, with transports
\[\Gamma_{A,B}(C)=\exp\{\log C+\log B-\log A\}.\]
All three operations preserve positive definiteness. This geometry is used in Section~\ref{sec:sim}. Other choices include the Frobenius and power metrics \citep{dryd:09}, the affine-invariant metric \citep{penn:06}, and the Log-Cholesky metric \citep{lin:19:1}. The latter also permits linear operations in unconstrained coordinates through the strictly lower-triangular entries and the logarithms of the diagonal entries of a Cholesky factor.
\end{example}

\begin{example}[Networks]
Economic relationships can themselves be outcomes. For example, countries connected by total bilateral trade form an undirected weighted network, with each edge recording the sum of trade flows in both directions. Such an outcome records how trade is distributed across connections, allowing policy comparisons to concern the pattern of trading relationships as well as aggregate trade.

For a fixed set of $m$ labeled nodes and nonnegative symmetric edge weights $a_{k\ell}$, the graph Laplacian has entries $L_{k\ell}=-a_{k\ell}$ for $k\neq\ell$ and $L_{kk}=\sum_{\ell\neq k}a_{k\ell}$. Under the Frobenius metric $d_F(L_1,L_2)=\|L_1-L_2\|_F$, geodesics and weighted Fr\'echet means are $\gamma_{L_1,L_2}(s)=(1-s)L_1+sL_2$ and $\bar L_w=\sum_{i=1}^n w_iL_i$ \citep{mull:22:11,seve:22}. Both operations average the corresponding edge weights on the common node set.
\end{example}

\begin{example}[Compositional outcomes]\label{ex:composition}
Sectoral employment shares and household expenditure shares describe allocations across categories. An intervention may change these allocations even when aggregate employment or spending changes little. The outcome is then a composition in the simplex $\Delta^{m-1}=\{x\in[0,1]^m:\sum_{k=1}^m x_k=1\}$, where $m\geq2$.

The componentwise square-root map $z=(\sqrt{x_1},\ldots,\sqrt{x_m})^\top$ places compositions, including those with zero shares, in the nonnegative orthant $\mathcal S_+^{m-1}=\{z\in[0,\infty)^m:\|z\|_2=1\}$ of the unit sphere \citep{scea:11,scea:14}. Under the spherical distance $d_S(z_1,z_2)=\arccos(z_1^\top z_2)$, the unique geodesic for $\theta=d_S(z_1,z_2)>0$ is
\[\gamma_{z_1,z_2}(s)=\frac{\sin\{(1-s)\theta\}}{\sin\theta}z_1+\frac{\sin(s\theta)}{\sin\theta}z_2,\qquad s\in[0,1].\]
Weighted Fr\'echet means minimize weighted squared spherical distances. Squaring the coordinates of the geodesic or mean returns the corresponding composition.
\end{example}

\begin{example}[Probability densities under the Fisher--Rao metric]
The joint density of household income and consumption records their marginal distributions and dependence, quantities relevant to the study of consumption smoothing \citep{blun:08}. Such outcomes allow a policy comparison to assess how several economic variables are distributed together.

Fisher--Rao geometry \citep{rao:45} provides a metric for univariate and multivariate densities through their square roots \citep{dai:22}. For a density $f$ on $\mathbb R^p$, $g=\sqrt f$ lies on the nonnegative part of the Hilbert sphere in $L^2(\mathbb R^p)$, with geodesic  distance  $d_{FR}(f_1,f_2)=\arccos\{\int_{\mathbb R^p}\sqrt{f_1(u)f_2(u)}\,du\}$. Geodesics and weighted Fr\'echet means  on this sphere are as in Example~\ref{ex:composition}, using the $L^2$ inner product in place of the Euclidean inner product, and pointwise squaring returns probability densities.
\end{example}

\section{Methodology and identification} \label{sec:method}

This section introduces two extensions of GSC. We first propose an AGSC estimator that combines GSC with regression adjustment, and then propose a GSDID estimator that combines unit and time weights. We establish conditions under which these methods recover the untreated potential outcome.

We observe panel data of random objects
\[
\{Y_{j,t}:j=1,\ldots,J+1,\ t=1,\ldots,T\},
\]
which take values in a uniquely geodesic metric space $(\mathcal M,d)$. Unit $j=1$ is exposed to an intervention after period $T_0$, whereas units $j=2,\ldots,J+1$ remain untreated throughout. Let $Y_{1,t}(N)$ and $Y_{1,t}(I)$ denote the untreated and treated potential outcomes of unit 1, respectively.

For $w=(w_2,\ldots,w_{J+1})^\prime$ taking values in the simplex
\[\Delta^{J-1}=\{w=(w_2, \ldots, w_{J+1})^\top\in\mathbb{R}^J:w_j\geq0,\sum_{j=2}^{J+1}w_j=1\},\]
define the weighted Fr\'echet mean for untreated units
\[
Y^{(w)}_{2:J+1,t}
=
\argmin_{\nu\in\mathcal M}
\sum_{j=2}^{J+1}w_jd^2(\nu,Y_{j,t}).
\]
For Euclidean outcomes, this reduces to the usual weighted mean, $Y^{(w)}_{2:J+1,t}=\sum_{j=2}^{J+1}w_jY_{j,t}$. The GSC weights are chosen to satisfy
\begin{equation} \label{eq:what}
\hat w \in \argmin_{w\in\Delta^{J-1}} \frac{1}{T_0} \sum_{t=1}^{T_0} d^2(Y_{1,t},Y^{(w)}_{2:J+1,t}),
\end{equation}
and the corresponding GSC counterfactual prediction of $Y_{1,t}(N)$ for $t=T_0+1,\ldots,T$ is
\[
\hat Y^{(\mathrm{GSC})}_{1,t}=Y^{(\hat w)}_{2:J+1,t}.
\]
For Euclidean outcomes, this construction reduces to the synthetic control method of \citet{AbGa03} and \citet{AbDiHa10}. We refer to \citet{KurisuGSC} for the construction and statistical properties of GSC for general random object outcomes.

For the conventional synthetic control method, two approaches have been proposed to address bias due to imperfect fit. \citet{BeFeRo21} combine synthetic control with regression adjustment, whereas \citet{ArAtHiImWa21} combine unit and time weights through synthetic DID. We extend these approaches to random object outcomes in metric spaces.  The previous Euclidean constructions rely on additive adjustments that are not applicable in a general metric space due to the absence of algebraic operations.  To overcome this challenge,  we employ  geodesic transports.
Throughout,  geodesic transport is the operation specified in Section~\ref{sec:pre}, which is assumed to satisfy Assumption~\ref{asm:trans}.

\subsection{Augmented geodesic synthetic control} \label{sec:agsc}

In this subsection, we introduce AGSC and establish a population condition under which it exactly recovers the untreated potential outcome. When the untreated outcome of the treated unit $Y_{1,t}(N)$ is not well approximated by a weighted Fr\'echet mean of the controls, the GSC counterfactual may exhibit non-negligible matching bias. We propose AGSC by extending the regression adjustment of \citet{BeFeRo21} to random object outcomes.

Denote by $X_{j,t}$ covariates taking values in a metric space $(\mathcal M_X,d_X)$, and let $Z_{j,1:T_0}=(Y_{j,1:T_0},X_{j,1:T_0})$. For each $t=T_0+1,\ldots,T$, consider a regression model $m_t(Z_{j,1:T_0})\in\mathcal M$ for $Y_{j,t}(N)$, where $\hat m_t$ denotes an   estimator for $m_t$ based on the control units. We do not further specify here  $m_t$ and the estimator $\hat m_t$; available implementations are provided by Fr\'echet regression \citep{mull:19:6} for the case of Euclidean predictors and geodesic optimal transport regression \citep{zhu:23}
for the case of random object predictors,
among other options.

For $w\in\Delta^{J-1}$, let
\[
m_t^{(w)}(Z_{2:J+1,1:T_0})=\argmin_{\nu\in\mathcal M}\sum_{j=2}^{J+1}w_j d^2(\nu,m_t(Z_{j,1:T_0})),
\]
and define $\hat m_t^{(w)}$ by replacing $m_t$ on the r.h.s. by $\hat m_t$.

For each $t=T_0+1,\ldots,T$, using geodesic transport, the AGSC prediction for $Y_{1,t}(N)$ is constructed as
\begin{equation}
\hat Y^{(\mathrm{AGSC})}_{1,t}=\Gamma_{\hat m_t^{(\hat w)}(Z_{2:J+1,1:T_0}),\hat m_t(Z_{1,1:T_0})}(\hat Y^{(\mathrm{GSC})}_{1,t}),
\label{eq:agsc}
\end{equation}
where $\hat w$ is the GSC weight and the corresponding treatment effect is estimated by the geodesic from $\hat Y^{(\mathrm{AGSC})}_{1,t}$ to $Y_{1,t}$, denoted by $\gamma_{\hat Y^{(\mathrm{AGSC})}_{1,t},Y_{1,t}}$.

The construction in \eqref{eq:agsc} can be interpreted as follows. The geodesic displacement from $\hat m_t^{(\hat w)}(Z_{2:J+1,1:T_0})$ to $\hat m_t(Z_{1,1:T_0})$ measures the discrepancy between the synthetic control and treated unit according to the regression model. AGSC applies this displacement to the GSC prediction $\hat Y^{(\mathrm{GSC})}_{1,t}$. For Euclidean outcomes with the Euclidean metric, \eqref{eq:agsc} reduces to
\[
\hat Y^{(\mathrm{AGSC})}_{1,t}=\hat m_t(Z_{1,1:T_0})+\sum_{j=2}^{J+1}\hat w_j\{Y_{j,t}-\hat m_t(Z_{j,1:T_0})\},
\]
which coincides with the augmented synthetic control estimator of \citet{BeFeRo21}.

To formalize this interpretation, let $\mathcal G(\mathcal M)=\{\gamma_{\alpha,\beta}:\alpha,\beta\in\mathcal M\}$ be the space of geodesics on $\mathcal M$, and for $\gamma_{\alpha_1,\beta_1},\gamma_{\alpha_2,\beta_2}\in\mathcal G(\mathcal M)$, define the relation $\gamma_{\alpha_1,\beta_1}\sim\gamma_{\alpha_2,\beta_2}$ if $\Gamma_{\alpha_1,\beta_1}(\omega)=\Gamma_{\alpha_2,\beta_2}(\omega)$ for every $\omega\in\mathcal M$. This is an equivalence relation on geodesics induced by the transport operation. Writing $Y^{(\mathrm{GSC})}_{1,t}(w)=Y^{(w)}_{2:J+1,t}$ for $w\in \Delta^{J-1}$, the following proposition formalizes the rationale for AGSC.

\begin{proposition}[Population geodesic bias correction] \label{prop:agsc}
Suppose Assumption \ref{asm:trans} holds. If
\[
\gamma_{m_t^{(w)}(Z_{2:J+1,1:T_0}),m_t(Z_{1,1:T_0})}\sim\gamma_{Y^{(\mathrm{GSC})}_{1,t}(w),Y_{1,t}(N)},
\]
then
\[
Y_{1,t}(N)=\Gamma_{m_t^{(w)}(Z_{2:J+1,1:T_0}),m_t(Z_{1,1:T_0})
}(Y^{(\mathrm{GSC})}_{1,t}(w)).
\]
\end{proposition}

\begin{proof}
By the definition of the equivalence relation,
\[
\gamma_{m_t^{(w)}(Z_{2:J+1,1:T_0}),m_t(Z_{1,1:T_0})}\sim\gamma_{Y^{(\mathrm{GSC})}_{1,t}(w),Y_{1,t}(N)}
\]
implies that
\[
\Gamma_{m_t^{(w)}(Z_{2:J+1,1:T_0}),m_t(Z_{1,1:T_0})}(\omega)=\Gamma_{Y^{(\mathrm{GSC})}_{1,t}(w),Y_{1,t}(N)}(\omega),
\]
for every $\omega\in\mathcal M$. Evaluating both sides at $\omega=Y^{(\mathrm{GSC})}_{1,t}(w)$ and using Assumption \ref{asm:trans}, we have
\[
\Gamma_{m_t^{(w)}(Z_{2:J+1,1:T_0}),m_t(Z_{1,1:T_0})}(Y^{(\mathrm{GSC})}_{1,t}(w))=\Gamma_{Y^{(\mathrm{GSC})}_{1,t}(w),Y_{1,t}(N)}(Y^{(\mathrm{GSC})}_{1,t}(w))=Y_{1,t}(N),
\]
where the last equality follows from $\Gamma_{\alpha,\beta}(\alpha)=\beta$.
\end{proof}

\begin{figure}[htbp]
\centering
\includegraphics[width=.80\textwidth]{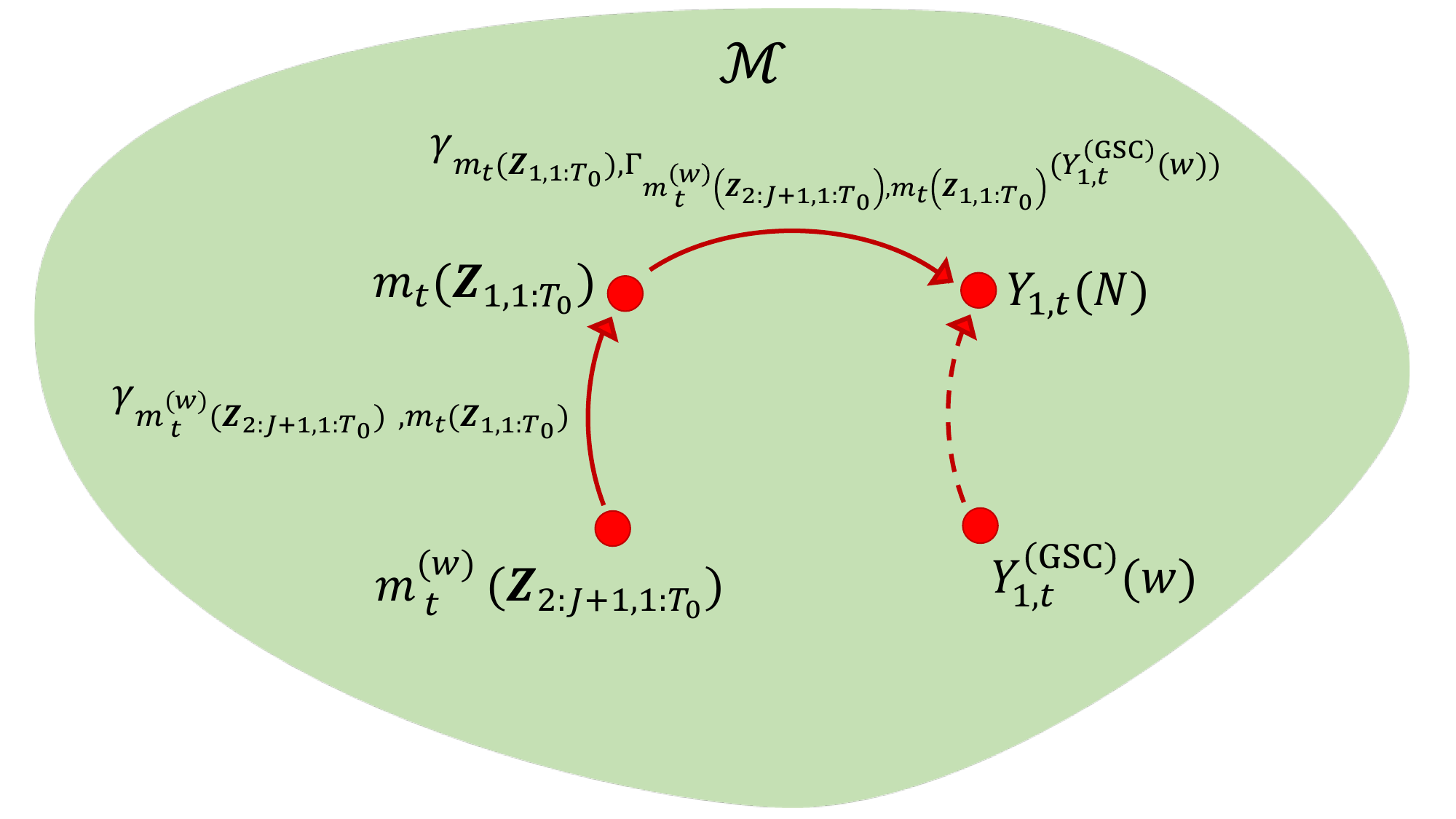}
\caption{Illustration of augmented geodesic synthetic control. The geodesic displacement implied by the regression adjustment is transported to the GSC prediction to correct its discrepancy from the untreated potential outcome.
}
\label{fig:agsc}
\end{figure}

This proposition shows that if the regression discrepancy represents the same geodesic displacement as the bias of the synthetic control prediction, applying this displacement to the GSC prediction
recovers the untreated potential outcome. Figure~\ref{fig:agsc} illustrates this bias correction. Section~\ref{sec:asy} establishes conditions under which the AGSC estimator based on estimated weights and regression functions consistently estimates the untreated potential outcome.
As mentioned, to implement this method, we need to specify an estimator $\hat m_t$ of the regression function $m_t$: for Euclidean predictors, global Fr\'echet regression \citep{mull:19:6} provides an option;  and for random object predictors one can utilize geodesic optimal transport regression  \citep{zhu:23}.

\subsection{Geodesic synthetic difference-in-differences} \label{sec:gsdid}

In this subsection, we introduce GSDID, which combines unit and time weighting. In Euclidean synthetic DID of \citet{ArAtHiImWa21}, the untreated counterfactual can be viewed as the treated unit’s weighted pre-treatment outcome adjusted by the estimated pre-to-post change among weighted controls. For random object outcomes, we implement this adjustment by utilizing geodesic transports.

Define the post-treatment Fr\'echet mean for unit $j$ by
\[
Y^{(\oplus)}_{j,T_0+1:T}=\argmin_{\nu\in\mathcal M}\frac{1}{T-T_0}\sum_{t=T_0+1}^{T}d^2(\nu,Y_{j,t}),
\]
and for the treated unit define
\[
Y^{(\oplus)}_{1,T_0+1:T}(D)=\argmin_{\nu\in\mathcal M}\frac{1}{T-T_0}\sum_{t=T_0+1}^{T}d^2(\nu,Y_{1,t}(D))\quad \mbox{ for } D\in\{N,I\}.
\]
The causal effect of interest is the geodesic $\gamma_{Y^{(\oplus)}_{1,T_0+1:T}(N),Y^{(\oplus)}_{1,T_0+1:T}(I)}$.

For synthetic DID, in addition to the unit weights $w\in\Delta^{J-1}$, we introduce time weights $\lambda=(\lambda_1,\ldots,\lambda_{T_0})^\prime\in\Delta^{T_0-1}$ and define the weighted Fr\'echet means
\[
Y^{(\lambda)}_{j,1:T_0}=\argmin_{\nu\in\mathcal M}\sum_{t=1}^{T_0}\lambda_t d^2(\nu,Y_{j,t}),\qquad Y^{(w,\lambda)}_{2:J+1,1:T_0}=\argmin_{\nu\in\mathcal M}\sum_{j=2}^{J+1}w_jd^2(\nu,Y^{(\lambda)}_{j,1:T_0}),
\]
\[
Y^{(w,\oplus)}_{2:J+1,T_0+1:T}=\argmin_{\nu\in\mathcal M}\sum_{j=2}^{J+1}w_jd^2(\nu,Y^{(\oplus)}_{j,T_0+1:T}).
\]
For GSDID, in addition to the GSC unit weights $\hat w$ in \eqref{eq:what}, we introduce time weights
\begin{equation} \label{eq:lamhat}
\hat\lambda \in \argmin_{\lambda\in\Delta^{T_0-1}}\frac{1}{J}\sum_{j=2}^{J+1}d^2(Y^{(\oplus)}_{j,T_0+1:T},Y^{(\lambda)}_{j,1:T_0}).
\end{equation}
Then the GSDID counterfactual prediction is defined as
\begin{equation} \label{eq:gsdid}
\hat Y^{(\mathrm{GSDID})}_{1,T_0+1:T}=\Gamma_{Y^{(\hat w,\hat \lambda)}_{2:J+1,1:T_0},Y^{(\hat w,\oplus)}_{2:J+1,T_0+1:T}}(Y^{(\hat \lambda)}_{1,1:T_0}),
\end{equation}
and the treatment effect $\gamma_{Y^{(\oplus)}_{1,T_0+1:T}(N),Y^{(\oplus)}_{1,T_0+1:T}(I)}$ is estimated by $\gamma_{\hat Y^{(\mathrm{GSDID})}_{1,T_0+1:T},Y^{(\oplus)}_{1,T_0+1:T}}$.

The transport in \eqref{eq:gsdid} has a direct DID interpretation. The displacement from the weighted pre-treatment control outcome $Y^{(\hat w,\hat\lambda)}_{2:J+1,1:T_0}$ to the weighted post-treatment control outcome $Y^{(\hat w,\oplus)}_{2:J+1,T_0+1:T}$ represents the estimated pre-to-post change among the controls. GSDID applies this displacement to the treated unit's weighted pre-treatment outcome $Y^{(\hat\lambda)}_{1,1:T_0}$. Note that for Euclidean outcomes with the Euclidean metric,
\[
\hat Y^{(\mathrm{GSDID})}_{1,T_0+1:T}=\sum_{t=1}^{T_0}\hat\lambda_tY_{1,t}+\frac{1}{T-T_0}\sum_{t=T_0+1}^{T}\sum_{j=2}^{J+1}\hat w_jY_{j,t}-\sum_{t=1}^{T_0}\sum_{j=2}^{J+1}\hat w_j\hat\lambda_tY_{j,t},
\]
which has the same form as the synthetic DID estimator of \citet{ArAtHiImWa21}.

We next establish conditions under which GSDID identifies the untreated counterfactual. Similar to the identification analysis of distributional synthetic control in \citet{guns:23}, we consider the untreated potential-outcome model
\begin{equation} \label{eq:gsdid-model}
Y_{j,t}(N)=g(U_j,V_t),\qquad j=1,\ldots,J+1,\quad t=1,\ldots,T,
\end{equation}
where $(U_j,V_t)\in\mathcal M\times\mathcal M$ are latent unit and time characteristics and $g:\mathcal M\times\mathcal M\to\mathcal M$ is a measurable map. For $w\in\Delta^{J-1}$ and $\lambda\in\Delta^{T_0-1}$, define
\begin{align*}
g^{(\oplus)}(U_j,V_{T_0+1:T}) & = \argmin_{\nu\in\mathcal M}\frac{1}{T-T_0}\sum_{t=T_0+1}^{T}d^2(\nu,g(U_j,V_t)),\\
g^{(\lambda)}(U_j,V_{1:T_0}) &=  \argmin_{\nu\in\mathcal M}\sum_{t=1}^{T_0}\lambda_t d^2(\nu,g(U_j,V_t)),\\
g^{(w)}(U_{2:J+1},V_t)&= \argmin_{\nu\in\mathcal M}\sum_{j=2}^{J+1}w_jd^2(\nu,g(U_j,V_t)),\\
g^{(w,\lambda)}(U_{2:J+1},V_{1:T_0})&= \argmin_{\nu\in\mathcal M}\sum_{j=2}^{J+1}w_jd^2(\nu,g^{(\lambda)}(U_j,V_{1:T_0})),\\
g^{(w,\oplus)}(U_{2:J+1},V_{T_0+1:T})&= \argmin_{\nu\in\mathcal M}\sum_{j=2}^{J+1}w_jd^2(\nu,g^{(\oplus)}(U_j,V_{T_0+1:T})).
\end{align*}
For each pre-treatment period, define the set of best-fitting unit weights
\[
W_t^*=\argmin_{w\in\Delta^{J-1}}d(g(U_1,V_t),g^{(w)}(U_{2:J+1},V_t)),\qquad t=1,\ldots,T_0,
\]
and, for each unit, define the set of best-fitting time weights
\[
\Lambda_j^*=\argmin_{\lambda\in\Delta^{T_0-1}}d(g^{(\oplus)}(U_j,V_{T_0+1:T}),g^{(\lambda)}(U_j,V_{1:T_0})),\qquad j=2,\ldots,J+1.
\]
We first impose the following regularity conditions.
\begin{assumption}[Existence] \label{asm:exist}
For every $w\in\Delta^{J-1}$ and $\lambda\in\Delta^{T_0-1}$, all the weighted Fr\'echet means defined above exist and are unique. Furthermore, $\bigcap_{t=1}^{T_0}W_t^*\neq\varnothing$ and $\bigcap_{j=2}^{J+1}\Lambda_j^*\neq\varnothing$.
\end{assumption}

We consider two alternative routes to identification. The first one utilizes  the following assumption.
\begin{assumption}[Synthetic-control identification] \label{asm:gsdid-sc}
 For each $t=1,\ldots,T_0$,
\[
W_t^*=\left\{w\in\Delta^{J-1}:g(U_1,V_t)=g^{(w)}(U_{2:J+1},V_t)\right\}.
\]
For each $\lambda\in\bigcap_{j=2}^{J+1}\Lambda_j^*$,
\[
\bigcap_{t=1}^{T_0}W_t^*\subset W_\lambda^*\cap W_\oplus^*,
\]
where
\begin{align*}
W_\lambda^*&=\left\{w\in\Delta^{J-1}:g^{(\lambda)}(U_1,V_{1:T_0})=g^{(w,\lambda)}(U_{2:J+1},V_{1:T_0})\right\},\\
W_\oplus^*&=\left\{w\in\Delta^{J-1}:g^{(\oplus)}(U_1,V_{T_0+1:T})=g^{(w,\oplus)}(U_{2:J+1},V_{T_0+1:T})\right\}.
\end{align*}
\end{assumption}

Assumption \ref{asm:gsdid-sc} requires the same unit weights to exactly reproduce the treated unit in all pre-treatment periods and to continue to reproduce the relevant pre- and post-treatment aggregates. This identification route is analogous to the perfect-replication argument in \citet{guns:23} and does not require   a parallel trend restriction.

The alternative route goes through the following geodesic parallel trends assumption and does not require exact reproduction of the treated unit by the controls.
\begin{assumption}[Geodesic parallel trends] \label{asm:gsdid-pt}
For every $w\in\bigcap_{t=1}^{T_0}W_t^*$ and $\lambda\in\bigcap_{j=2}^{J+1}\Lambda_j^*$,
\[
\Gamma_{\alpha,\beta}(g^{(\lambda)}(U_1,V_{1:T_0}))=g^{(\oplus)}(U_1,V_{T_0+1:T}),
\]
where $\alpha=g^{(w,\lambda)}(U_{2:J+1},V_{1:T_0})$ and $\beta=g^{(w,\oplus)}(U_{2:J+1},V_{T_0+1:T})$.
\end{assumption}

This assumption is the geodesic analogue of parallel trends. The unit weights $w$ need only provide the best pre-treatment fit; exact unit balance is not required. The control pre-to-post displacement is required to transport the treated unit's pre-treatment aggregate to its untreated post-treatment aggregate. For Euclidean outcomes with the Euclidean metric, Assumption \ref{asm:gsdid-pt} becomes
\[
g^{(\lambda)}(U_1,V_{1:T_0})+\left\{g^{(w,\oplus)}(U_{2:J+1},V_{T_0+1:T})-g^{(w,\lambda)}(U_{2:J+1},V_{1:T_0})\right\}=g^{(\oplus)}(U_1,V_{T_0+1:T}),
\]
which has the standard DID interpretation.

We now state the main identification result. Define the GSDID unit and time weights by
\begin{align*}
w^*&\in\argmin_{w\in\Delta^{J-1}}\frac{1}{T_0}\sum_{t=1}^{T_0}d^2\{g(U_1,V_t),g^{(w)}(U_{2:J+1},V_t)\},\\
\lambda^*&\in\argmin_{\lambda\in\Delta^{T_0-1}}\frac{1}{J}\sum_{j=2}^{J+1}d^2\{g^{(\oplus)}(U_j,V_{T_0+1:T}),g^{(\lambda)}(U_j,V_{1:T_0})\}.
\end{align*}
\begin{theorem}[Identification of GSDID] \label{thm:gsdid-id}
Suppose Assumptions \ref{asm:trans} and \ref{asm:exist} hold. Define
\[
Y^{(\mathrm{GSDID})}_{1,T_0+1:T}=\Gamma_{g^{(w^*,\lambda^*)}(U_{2:J+1},V_{1:T_0}),g^{(w^*,\oplus)}(U_{2:J+1},V_{T_0+1:T})}(g^{(\lambda^*)}(U_1,V_{1:T_0})).
\]
If either Assumption \ref{asm:gsdid-sc} or Assumption \ref{asm:gsdid-pt} holds, then
\[
Y^{(\mathrm{GSDID})}_{1,T_0+1:T}=g^{(\oplus)}(U_1,V_{T_0+1:T})=Y^{(\oplus)}_{1,T_0+1:T}(N).
\]
\end{theorem}

\begin{proof}[Proof sketch]
Because the intersections of the period-specific and unit-specific
minimizer sets are nonempty, the aggregate criteria attain the sums
of their componentwise minima. Hence, any minimizer of the aggregate
criteria belongs to the corresponding intersections. Thus, we have $w^*\in\bigcap_{t=1}^{T_0}W_t^*$ and $\lambda^*\in\bigcap_{j=2}^{J+1}\Lambda_j^*$. Under Assumption~\ref{asm:gsdid-sc}, the weighted control aggregates then coincide with the corresponding treated-unit aggregates, and the endpoint property of the transport map yields the result. Under Assumption~\ref{asm:gsdid-pt}, the result follows directly from the geodesic parallel-trends restriction. A complete proof is given in Appendix \ref{app:thm1}.
\end{proof}

\begin{figure}[htbp]
\centering
\includegraphics[width=.72\textwidth]{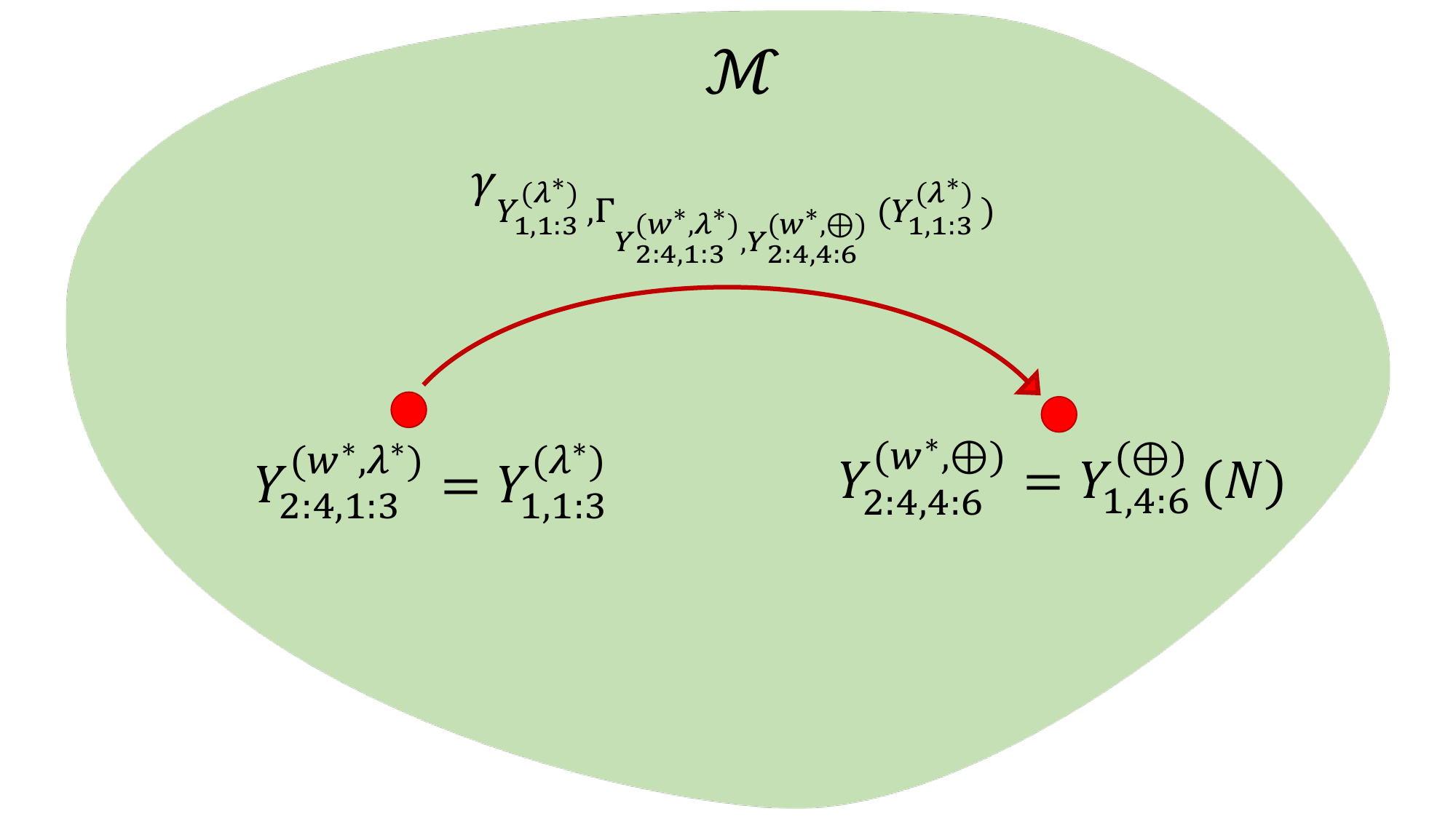}
\caption{GSDID under synthetic-control identification. Exact unit balance identifies the pre- and post-treatment levels.
}
\label{fig:gsdid-sc}
\end{figure}

\begin{figure}[htbp]
\centering
\includegraphics[width=.72\textwidth]{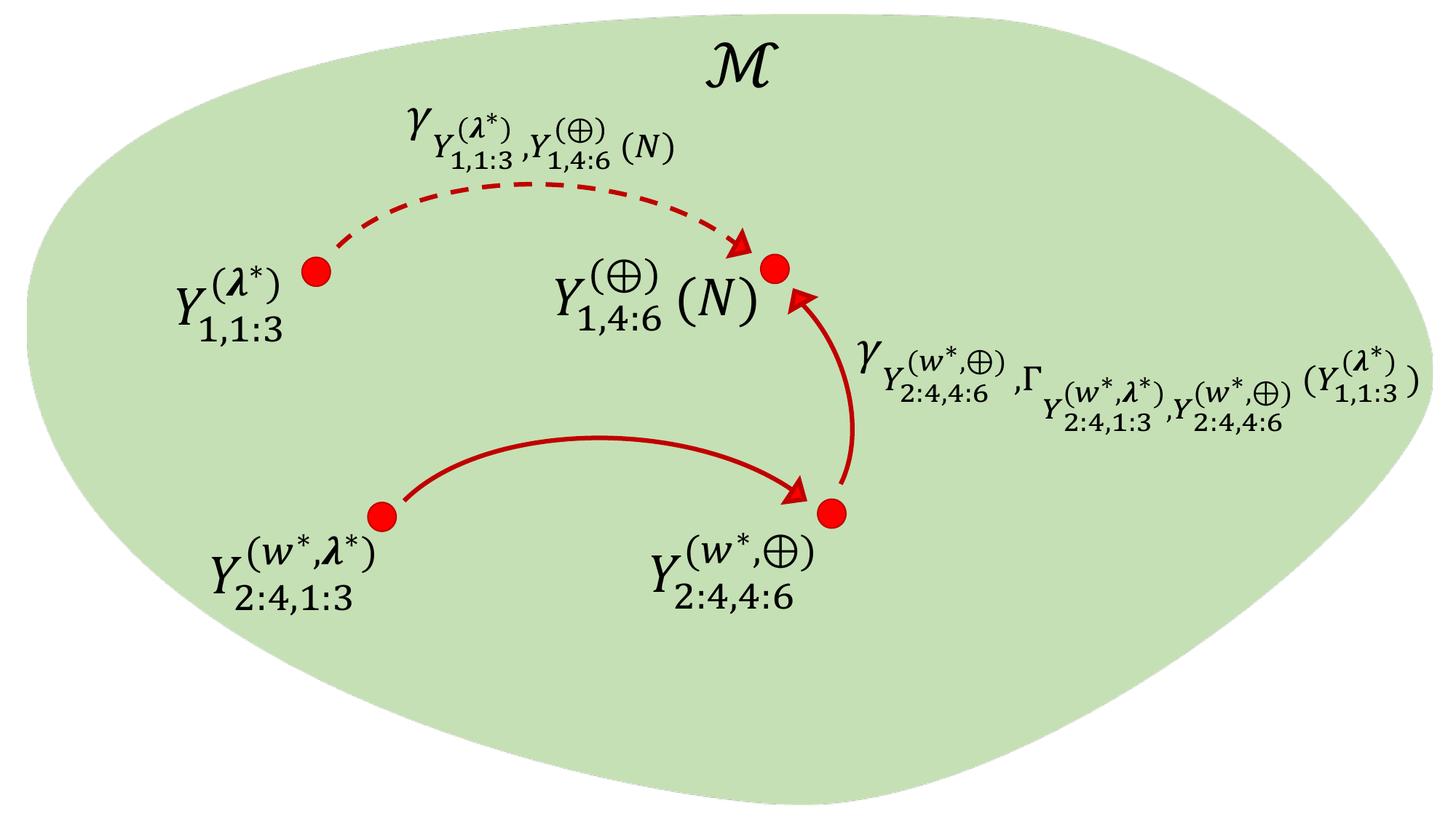}
\caption{GSDID under geodesic parallel trends. Exact unit balance need not hold; instead, the pre-to-post displacement among the weighted controls is transported to the treated unit.
}
\label{fig:gsdid-pt}
\end{figure}

Theorem \ref{thm:gsdid-id} gives two distinct routes to identification. Under Assumption \ref{asm:gsdid-sc}, exact unit balance identifies the relevant pre- and post-treatment levels, and no parallel-trend restriction is needed. Under Assumption \ref{asm:gsdid-pt}, exact unit balance may fail, but the pre-to-post displacement of the weighted controls correctly transports the treated unit's weighted pre-treatment outcome to its untreated post-treatment outcome. In this sense, GSDID admits two alternative routes to identification. Figures \ref{fig:gsdid-sc} and \ref{fig:gsdid-pt} illustrate these two
identification routes.

\begin{remark}[Relation to GSC and geodesic DID]\label{rem:gdid}
GSDID combines the time-weighting flexibility of synthetic DID with the unit-weighting flexibility of synthetic control. Relative to GSC, GSDID introduces time weights $\lambda$ that determine the pre-treatment reference point for the control pre-to-post displacement. Conversely, when $T_0=1$, $T=2$, and the unit weights equal $w_{\mathrm{unif}}=(1/J,\ldots,1/J)^\top$, the GSDID construction reduces to
\[\hat Y^{(\mathrm{GSDID})}_{1,2}=\Gamma_{Y^{(w_{\mathrm{unif}})}_{2:J+1,1},Y^{(w_{\mathrm{unif}})}_{2:J+1,2}}(Y_{1,1}),\]
which is equivalent to the geodesic DID estimator of \citet{zhou:26}. Relative to geodesic DID, GSDID introduces unit weights $w$ that allow the controls to adapt to the treated unit. Thus, GSDID combines unit and time weighting in a single geodesic construction.
\end{remark}

\section{Asymptotic theory} \label{sec:asy}

We now develop asymptotic theory for AGSC and GSDID in the presence of stochastic perturbations. The asymptotic regimes for the two methods are different. For AGSC, we keep the number of control units $J$ fixed and let the number of pre-treatment periods $T_0$ tend to infinity. This analysis follows the perturbed population approach developed for GSC in \citet{KurisuGSC}: the criterion based on the observed random objects need not have a unique population minimizer, and the estimated weights are therefore allowed to converge to a set-valued perturbed population target.

For GSDID, both the number of control units and the number of pre-treatment periods may increase. Rather than imposing detailed sufficient conditions that would guarantee uniform consistency over the growing simplices of unit and time weights, we derive a robustness bound in terms of the approximation errors of the estimated weights to the latent identifying sets. This separates the identification property of GSDID from the statistical problem of learning increasingly high-dimensional weights.

\subsection{Augmented geodesic synthetic control} \label{sec:AGSC-asy}

For AGSC, consider the perturbed untreated-outcome model
\begin{equation} \label{eq:perturbed-agsc}
Y_{j,t}(N)=g_t(\mathcal P_{j,t}(U_j)),\qquad j=1,\ldots,J+1,
\end{equation}
where $U_j\in\mathcal M$ is a latent unit-specific object, $\mathcal P_{j,t}:\mathcal M\to\mathcal M$ is a random perturbation map, and $g_t:\mathcal M\to\mathcal M$ is a deterministic measurable map. For $w\in\Delta^{J-1}$, define the latent and perturbed weighted Fr\'echet means
\[
G_t(w)=\argmin_{\nu\in\mathcal M}\sum_{j=2}^{J+1}w_jd^2(\nu,g_t(U_j)),\qquad \hat G_t(w)=\argmin_{\nu\in\mathcal M}\sum_{j=2}^{J+1}w_jd^2(\nu,g_t(\mathcal P_{j,t}(U_j))).
\]
Note that $\hat G_t(w)=Y^{(w)}_{2:J+1,t}$ under \eqref{eq:perturbed-agsc}. Thus, the GSC weight estimator in \eqref{eq:what} satisfies
\[
\hat w \in \argmin_{w\in\Delta^{J-1}}
\hat Q(w),\qquad \hat Q(w)=\frac{1}{T_0}\sum_{t=1}^{T_0}d^2(Y_{1,t},\hat G_t(w)).
\]
Let $Q^*(w)$ be the limiting criterion of $\hat Q(w)$, and $W^*=\argmin_{w\in\Delta^{J-1}}Q^*(w)$. The set $W^*$ is allowed to contain more than one element.

We impose the following high-level conditions based on the GSC theory of \citet{KurisuGSC}. Let $d_1(a,A)=\inf_{b\in A}\|a-b\|_1$ for a point $a$ and a nonempty set $A$.

\begin{assumption}[Perturbed GSC criterion] \label{asm:AGSC-asy1}
The limiting criterion $Q^*$ is continuous, $W^*$ is nonempty, and
\[
\sup_{w\in\Delta^{J-1}}|\hat Q(w)-Q^*(w)|=o_p(1).
\]
For every $\varepsilon>0$,
\[
\inf_{d_1(w,W^*)\geq\varepsilon}Q^*(w)>\inf_{w\in\Delta^{J-1}}Q^*(w).
\]
For some $\kappa\in(0,1]$ and each fixed $h\geq1$,
\[
d(\hat G_{T_0+h}(w_1),\hat G_{T_0+h}(w_2))=O_p(\|w_1-w_2\|_1^\kappa)\quad \mbox{ uniformly over } w_1,w_2\in\Delta^{J-1}.
\]
\end{assumption}
The first two conditions impose uniform convergence and separation of the limiting criterion, while the last condition controls the sensitivity of the perturbed weighted Fr\'echet mean to the weights. Together, they imply consistency of $\hat w$ for the set $W^*$.

\begin{assumption}[Stability of geodesic transport] \label{asm:AGSC-asy2}
There exist finite constants $C_1,C_2$ such that for all $\alpha,\beta,\alpha_1,\beta_1,\alpha_2,\beta_2,\omega,\zeta\in\mathcal M$,
\begin{align*}
d(\Gamma_{\alpha,\beta}(\omega),\Gamma_{\alpha,\beta}(\zeta))
&\leq C_1d(\omega,\zeta),\\
d(\Gamma_{\alpha_1,\beta_1}(\omega),\Gamma_{\alpha_2,\beta_2}(\omega))&\leq C_2\{d(\alpha_1,\alpha_2)+d(\beta_1,\beta_2)\}.
\end{align*}
\end{assumption}
This assumption requires the geodesic transport map to be stable with respect to both its argument and its endpoints. Based on the population regression $m_t$ defined in Section \ref{sec:agsc}, let $M_{1,t}=m_t(Z_{1,1:T_0})$ and define $\hat{M}_{1,t} = \hat m_t(Z_{1,1:T_0})$,
\begin{align*}
M_t(w) &=\argmin_{\nu\in\mathcal M}\sum_{j=2}^{J+1}w_j d^2(\nu,m_t(Z_{j,1:T_0})),\\
\hat M_t(w) &=\argmin_{\nu\in\mathcal M}\sum_{j=2}^{J+1}w_j d^2(\nu,\hat m_t(Z_{j,1:T_0})).
\end{align*}

\begin{assumption}[Regression estimation] \label{asm:AGSC-asy3}
For each fixed $h\geq1$ and $t=T_0+h$, there exists a sequence $r_{T_0}=o(1)$ such that
\begin{align*}
 & \sup_{w\in\Delta^{J-1}}d\{\hat M_t(w),M_t(w)\}+d(\hat M_{1,t},M_{1,t})=O_p(r_{T_0}),\\
 & d\{M_t(w_1),M_t(w_2)\}=O(\|w_1-w_2\|_1^\kappa)\quad \mbox{ uniformly over } w_1,w_2\in\Delta^{J-1}.
\end{align*}
\end{assumption}
The first condition requires uniform consistency of the estimated regression objects, while the second controls the sensitivity of their weighted Fr\'echet mean to the specific weights. Define the latent population augmented prediction by
\[
A_t(w)=\Gamma_{M_t(w),M_{1,t}}(G_t(w)).
\]
The following result decomposes the prediction error of AGSC into  three components: the population augmentation bias, the post-treatment perturbation, and estimation errors.
\begin{theorem}[Prediction-error bound for AGSC] \label{thm:AGSC-asy}
Suppose Assumptions \ref{asm:AGSC-asy1}-\ref{asm:AGSC-asy3} hold. Then for fixed $h\geq1$ and $t=T_0+h$,
\begin{equation} \label{eq:agsc-main-bound}
d(\hat Y^{(\mathrm{AGSC})}_{1,t},Y_{1,t}(N))\leq B_{A,t}+C\rho_t+O_p(r_{T_0})+o_p(1),
\end{equation}
for a finite constant $C$, where
\begin{align*}
B_{A,t}&=\sup_{w\in W^*}d(g_t(U_1),A_t(w)),\qquad \mbox{(population augmentation bias)}\\
\rho_t&=d(Y_{1,t}(N),g_t(U_1))+\sup_{w\in W^*}d(\hat G_t(w),G_t(w)).\qquad \mbox{(perturbation magnitude)}
\end{align*}
\end{theorem}
This result extends the prediction-error bound for GSC in \citet{KurisuGSC} to AGSC. Related prediction-error bounds for augmented synthetic control estimators were  obtained by \citet{BeFeRo21} in Euclidean settings under linear and factor models. This bound separates four sources of prediction error for $Y_{1,t}(N)$ by AGSC. The first term is the population augmentation bias, the second term is due to stochastic perturbations, the third term is due to regression estimation for $m_t$, and the final term is due to estimation of the GSC weights.

The population augmentation bias vanishes under the geodesic
equivalence condition in Proposition~\ref{prop:agsc}. In particular, if
\[
\gamma_{M_t(w),M_{1,t}}\sim \gamma_{G_t(w),g_t(U_1)} \qquad \text{for every } w\in W^*,
\]
then $B_{A,t}=0$. The prediction-error bound immediately yields the following consistency result.
\begin{corollary}[Consistency of AGSC] \label{cor:AGSC}
Suppose the conditions of Theorem \ref{thm:AGSC-asy} hold, and for fixed $h\geq1$, $B_{A,T_0+h}=o(1)$ and $\rho_{T_0+h}=o_p(1)$. Then
\[
d(\hat Y^{(\mathrm{AGSC})}_{1,T_0+h},Y_{1,T_0+h}(N))=o_p(1)\quad \mbox{ as } T_0\to\infty.
\]
\end{corollary}
Thus, AGSC can be consistent even when the population GSC approximation is imperfect, as long as the remaining population augmentation bias and stochastic perturbations vanish asymptotically.

\subsection{Geodesic synthetic difference-in-differences} \label{sec:gsdid-asy}

We next study GSDID under stochastic perturbations. Consider the perturbed untreated-outcome model
\begin{equation} \label{eq:perturbed-gsdid}
Y_{j,t}(N)=g(\mathcal P_{j,t}(U_j),V_t),
\end{equation}
where $U_j\in\mathcal M$ and $V_t\in\mathcal M$ are latent unit and time characteristics, respectively, and $\mathcal P_{j,t}:\mathcal M\to\mathcal M$ is a random perturbation map. The corresponding latent unperturbed outcomes are $g(U_j,V_t)$. For $j=1,\ldots,J+1$, $\lambda\in\Delta^{T_0-1}$, and $w\in\Delta^{J-1}$, define
\[\begin{aligned}
G_j^{(\lambda)}&=\argmin_{\nu\in\mathcal M}\sum_{t=1}^{T_0}\lambda_t d^2(\nu,g(U_j,V_t)),\\
G_j^{(\oplus)}&=\argmin_{\nu\in\mathcal M}\frac{1}{T-T_0}\sum_{t=T_0+1}^{T}d^2(\nu,g(U_j,V_t)),\\
G^{(w,\lambda)}&=\argmin_{\nu\in\mathcal M}\sum_{j=2}^{J+1}w_jd^2(\nu,G_j^{(\lambda)}),\\
G^{(w,\oplus)}&=\argmin_{\nu\in\mathcal M}\sum_{j=2}^{J+1}w_jd^2(\nu,G_j^{(\oplus)}),
\end{aligned}\]
and their sample counterparts
\[\begin{aligned}
\hat G_j^{(\lambda)}&=\argmin_{\nu\in\mathcal M}\sum_{t=1}^{T_0}\lambda_t d^2(\nu,Y_{j,t}),\\
\hat G_j^{(\oplus)}&=\argmin_{\nu\in\mathcal M}\frac{1}{T-T_0}\sum_{t=T_0+1}^{T}d^2(\nu,Y_{j,t}),\\
\hat G^{(w,\lambda)}&=\argmin_{\nu\in\mathcal M}\sum_{j=2}^{J+1}w_jd^2(\nu,\hat G_j^{(\lambda)}),\\
\hat G^{(w,\oplus)}&=\argmin_{\nu\in\mathcal M}\sum_{j=2}^{J+1}w_jd^2(\nu,\hat G_j^{(\oplus)}).
\end{aligned}\]
Then we define the latent and observed GSDID mappings by
\[
\Psi(w,\lambda)=\Gamma_{G^{(w,\lambda)},G^{(w,\oplus)}}(G_1^{(\lambda)}),\qquad \hat\Psi(w,\lambda)=\Gamma_{\hat G^{(w,\lambda)},\hat G^{(w,\oplus)}}(\hat G_1^{(\lambda)}),
\]
respectively, so that the GSDID counterfactual prediction introduced in Section~\ref{sec:gsdid} can be written as $\hat Y^{(\mathrm{GSDID})}_{1,T_0+1:T}=\hat\Psi(\hat w,\hat\lambda)$. Based on the sets of best-fitting weights defined in Section~\ref{sec:gsdid}, let $W^*_{J,T_0}=\bigcap_{t=1}^{T_0}W_t^*$ and $\Lambda^*_{J,T_0}=\bigcap_{j=2}^{J+1}\Lambda_j^*$. Note that under either Assumption \ref{asm:gsdid-sc} or \ref{asm:gsdid-pt}, we have
\[
\Psi(w,\lambda)=G_1^{(\oplus)} \quad \mbox{ for all } (w,\lambda)\in W^*_{J,T_0}\times\Lambda^*_{J,T_0}.
\]

Since both $J$ and $T_0$ may increase, we state properties of $\hat Y^{(\mathrm{GSDID})}_{1,T_0+1:T}$ in terms of the distances of the estimated weights from the latent identifying sets. To translate these weight approximation errors into prediction errors, we impose the following stability condition on the latent GSDID aggregates.
\begin{assumption}[Stability of GSDID aggregates] \label{asm:GSDID-asy}
There exist $\kappa\in(0,1]$ and finite $C$ such that for all $w_1,w_2\in\Delta^{J-1}$ and $\lambda_1,\lambda_2\in\Delta^{T_0-1}$,
\begin{align*}
d(G_1^{(\lambda_1)},G_1^{(\lambda_2)})&\leq C\|\lambda_1-\lambda_2\|_1^\kappa,\\
d(G^{(w_1,\lambda_1)},G^{(w_2,\lambda_2)})&\leq C\{\|w_1-w_2\|_1^\kappa+\|\lambda_1-\lambda_2\|_1^\kappa\},\\
d(G^{(w_1,\oplus)},G^{(w_2,\oplus)})&\leq C\|w_1-w_2\|_1^\kappa.
\end{align*}
\end{assumption}
This assumption controls the sensitivity of the latent GSDID aggregates to changes in the unit and time weights. We now give a robustness bound that does not impose either of the two identification conditions.
\begin{theorem}[Robustness bound for GSDID] \label{thm:GSDID-asy}
Suppose Assumptions \ref{asm:trans}, \ref{asm:exist}, \ref{asm:AGSC-asy2}, and \ref{asm:GSDID-asy} hold. Then
\begin{equation} \label{eq:gsdid-robustness}
d(\hat Y^{(\mathrm{GSDID})}_{1,T_0+1:T},Y^{(\oplus)}_{1,T_0+1:T}(N))\leq B_{J,T_0}+C\{a_{J,T_0}^{\kappa}+b_{J,T_0}^{\kappa}+\rho_{J,T_0}\},
\end{equation}
for a finite constant $C$, where
\[
B_{J,T_0}=\sup_{(w,\lambda)\in W^*_{J,T_0}\times\Lambda^*_{J,T_0}}d(\Psi(w,\lambda),G_1^{(\oplus)})
\]
is the maximal population GSDID discrepancy over the latent identifying sets,
\[
a_{J,T_0}=d_1(\hat w,W^*_{J,T_0}),\qquad b_{J,T_0}=d_1(\hat\lambda,\Lambda^*_{J,T_0})
\]
are the approximation errors of the estimated unit and time weights to their respective latent identifying sets, and
\[
\rho_{J,T_0}=d(\hat G_1^{(\hat\lambda)},G_1^{(\hat\lambda)})+d(\hat G^{(\hat w,\hat\lambda)},G^{(\hat w,\hat\lambda)})+d(\hat G^{(\hat w,\oplus)},G^{(\hat w,\oplus)})+d(Y_{1,T_0+1:T}^{(\oplus)}(N),G_1^{(\oplus)})
\]
measures the discrepancy between the observed perturbed Fr\'echet aggregates entering GSDID and their latent counterparts.
\end{theorem}
This theorem separates the population GSDID discrepancy from the statistical errors induced by estimating the unit weights, estimating the time weights, and observing perturbed rather than latent random-object outcomes. Importantly, the result does not require the unit or time weights to be consistently estimable over an unrestricted growing-dimensional simplex.

Under either of the identification routes in Section \ref{sec:gsdid}, the population discrepancy $B_{J,T_0}$ vanishes, so we obtain the following consistency result.
\begin{corollary}[Consistency of GSDID] \label{cor:GSDID-asy}
Suppose the conditions of Theorem \ref{thm:GSDID-asy} hold and either Assumption \ref{asm:gsdid-sc} or Assumption \ref{asm:gsdid-pt} holds. If $a_{J,T_0}=o_p(1)$, $b_{J,T_0}=o_p(1)$, and $\rho_{J,T_0}=o_p(1)$, then
\[
d(\hat Y^{(\mathrm{GSDID})}_{1,T_0+1:T},Y^{(\oplus)}_{1,T_0+1:T}(N))=o_p(1).
\]
\end{corollary}
The corollary gives a large-sample counterpart to the two-route identification result in Section \ref{sec:gsdid}. GSDID remains consistent if either identification route is valid, provided that the estimated unit and time weights approach the corresponding latent identifying sets and the effect of stochastic perturbations vanishes.

\begin{remark}[Learning unit and time weights]
The conditions $a_{J,T_0}=o_p(1)$ and $b_{J,T_0}=o_p(1)$ are deliberately stated at a high level. If $J$ is fixed, consistency of the unit weights can be obtained from a conventional uniform M-estimation argument as $T_0\to\infty$, as in GSC. Similarly, if $T_0$ is fixed, consistency of the time weights can be obtained as $J\to\infty$. When both $J$ and $T_0$ increase, the unit- and time-weight spaces increase in dimension, and additional conditions are generally needed to establish $a_{J,T_0}=o_p(1)$ and $b_{J,T_0}=o_p(1)$. Such conditions may, for example, restrict the complexity of the admissible weight classes. We leave these weight-learning conditions unrestricted because the identification and robustness properties of GSDID do not depend on a particular method for learning the weights.
\end{remark}

\begin{remark}[Placebo permutation test]\label{rem:placebo}
For each unit $j=1,\ldots,J+1$, we compute a GSDID counterfactual by assigning treatment to that unit and using all remaining units as controls. Let $S_j$ be the distance under $d$ between its observed post-treatment Fr\'echet mean and its counterfactual prediction. The upper-tail rank fraction for unit 1 is $\{1+\sum_{j=2}^{J+1}\mathbf{1}(S_j\geq S_1)\}/(J+1)$. Under a sharp null of no treatment effect and an assignment mechanism that makes the treated unit exchangeable across these assignments, this fraction is a permutation $p$-value. Without that assignment justification, it provides a descriptive placebo comparison.
\end{remark}

\begin{remark}[Extensions]\label{rem:gsdid-extensions}
GSDID can be extended to causal effects at individual post-treatment time points and to multiple treated units. For the former, for each $t=T_0+1,\ldots,T$, the time weights can be chosen as
\[\hat\lambda^{[t]}\in\argmin_{\lambda\in\Delta^{T_0-1}} \frac{1}{J}\sum_{j=2}^{J+1} d^2(Y_{j,t},Y^{(\lambda)}_{j,1:T_0}).\]
The GSDID construction can then be applied separately at each post-treatment time point using $\hat\lambda^{[t]}$, yielding estimates of the causal effects at $t=T_0+1,\ldots,T$. The method can also accommodate multiple treated units by replacing the treated outcome with its Fr\'echet mean across treated units. These two extensions can be combined to study time-specific causal effects with multiple treated units.
\end{remark}

\section{\texorpdfstring{Simulation evidence on augmentation\\and weighting}{Simulation evidence on augmentation and weighting}}\label{sec:sim}

A synthetic control can fit the treated unit poorly because the treated level lies outside the range that weighted combinations of the controls can reach, or because units respond differently to common time changes. Our simulations separate these two sources of mismatch, examine how augmentation and time weighting correct them, and ask what unit weighting adds to AGSC when the outcome regression omits a unit characteristic.

We consider $3\times3$ symmetric positive-definite (SPD) outcomes with the Log-Euclidean metric $d(A,B)=\|\log A-\log B\|_F$, under which weighted Fr\'echet means and geodesic transport are weighted averages and additive displacements of matrix logarithms, mapped back by the matrix exponential $\exp$ (Section~\ref{sec:pre}). Let $e_1,e_2,e_3$ denote the standard basis of $\mathbb R^3$, and define the Frobenius-orthonormal matrices $H_1=e_1e_1^\top$, $H_2=(e_1e_2^\top+e_2e_1^\top)/\sqrt{2}$, and $H_3=e_2e_2^\top$. Untreated outcomes follow
\[Y_{j,t}(N)=\exp\{0.3I_3+a_jH_1+b_jf_tH_2+0.5f_tH_3+0.1E_{j,t}\}.\]
In log coordinates, $a_j$ sets the baseline level of unit $j$, the trend loading $b_j$ determines its response to the time factor $f_t$, and $0.5f_tH_3$ is a time change common to all units. The baseline characteristic $X_{j,t}=a_j$ is observed; the trend loading is not. The perturbation $E_{j,t}$ is symmetric, and its six coordinates in the Frobenius-orthonormal basis formed by $e_ke_k^\top$ and $(e_ke_\ell^\top+e_\ell e_k^\top)/\sqrt{2}$, $k<\ell$, are independent $\operatorname{Unif}[-\sqrt{3},\sqrt{3}]$ variables, independently across units and periods. The pre-treatment factors $f_1,\ldots,f_{T_0}$ are equally spaced on $[-1,1]$, and a single post-treatment period has $f_{T_0+1}=0.75$.

The four settings differ in how the treated unit's level and trend loading relate to those of the donors. In the first three, the donor levels $a_2,\ldots,a_{J+1}$ are equally spaced on $[-1,1]$.
\begin{enumerate}
\item Exact unit balance: $a_1=0.5$ and $b_j=a_j$ for every unit. Unit weights that reproduce $a_1$ also reproduce $b_1$, and hence the treated latent outcome in every period, so no correction is needed.
\item Persistent level imbalance: $a_1=1.5$ and $b_j=1$ for every unit. The treated level lies outside the range of the donor levels, but all units share the same time change.
\item Heterogeneous trends: $a_1=1.5$ and $b_j=a_j$ for every unit, so the level imbalance comes with time changes that differ across units.
\item Omitted trend loading: $(a_1,b_1)=(0.5,0.75)$, and at each of $J/2$ equally spaced levels $a$ on $[-1,1]$ there are two donors, with $b=-1$ and $b=1$. The treated pair lies inside the convex hull of the donor pairs $(a_j,b_j)$, so unit weights can balance both characteristics.
\end{enumerate}

For AGSC, the outcome model is a global Fr\'echet regression \citep{mull:19:6} of donor post-treatment outcomes on $(1,a_j)$, here multivariate least squares in log coordinates; it is correctly specified in the first three settings and omits the trend loading in the fourth. Comparing AGSC with GSC and with the regression alone separates the contributions of regression adjustment and unit weighting. GSDID is compared with geodesic DID (GDID), which applies the GSDID construction with uniform unit and time weights (see Remark~\ref{rem:gdid}), and with uniform-time GSDID, which keeps the estimated unit weights but sets all time weights equal. Estimation uses the pre-treatment outcomes, the donor post-treatment outcomes, and the baseline covariate. We consider $J\in\{20,50\}$ donors and $T_0\in\{20,100\}$ pre-treatment periods, with 500 replications each. Accuracy is the root mean squared metric error for predicting the realized untreated outcome $Y_{1,T_0+1}(N)$. This target includes the perturbation $0.1E_{1,T_0+1}$, whose six coordinates each have variance $0.01$, so even a prediction equal to the latent untreated outcome has error $0.1\sqrt{6}\approx0.245$; this floor does not depend on $J$ or $T_0$.

Table~\ref{tab:simulation} shows that no method is best in every setting, but AGSC and GSDID are the only methods whose errors stay below $0.37$ in all four settings. Each of the other four methods omits part of AGSC or GSDID and has errors of about $0.5$ or more in a setting where that part matters. When the treated level lies outside the range of the donor levels, GSC cannot reproduce it, and its errors are about $0.60$ under persistent level imbalance and $0.72$ under heterogeneous trends; AGSC and GSDID reduce them to between $0.31$ and $0.36$. With a common time change, GDID does even better, with errors close to the floor, because differencing removes the level mismatch without estimating any weights. Once trend loadings vary across units, however, GDID fails, with errors of about $1.15$ under heterogeneous trends and $0.45$ and $0.62$ in the other two settings. Under heterogeneous trends, GSDID also needs its estimated time weights: equal weights give $\sum_{t=1}^{T_0}\lambda_tf_t=0$ and raise its errors to about $0.50$. The estimated weights target $\sum_{t=1}^{T_0}\lambda_tf_t=0.75$, which makes each unit's time-weighted pre-treatment latent outcome equal to its post-treatment one and so removes the trend mismatch left after unit weighting.

\begin{landscape}
\begin{table}[htbp]
\centering
\footnotesize
\setlength{\tabcolsep}{3pt}
\setlength{\defaultaddspace}{2pt}
\captionsetup{skip=6pt}
\begin{tabular}{rrcccccc}
\toprule
$J$ & $T_0$ & GSC & Regression & GDID & Uniform-time GSDID & AGSC & GSDID \\
\midrule
\multicolumn{8}{l}{Exact unit balance} \\
20 & 20 & 0.263 (0.002) & 0.254 (0.002) & 0.454 (0.004) & 0.268 (0.003) & 0.261 (0.002) & 0.280 (0.003) \\
20 & 100 & 0.258 (0.002) & 0.256 (0.002) & 0.454 (0.004) & 0.259 (0.002) & 0.257 (0.002) & 0.270 (0.002) \\
50 & 20 & 0.260 (0.002) & 0.249 (0.002) & 0.451 (0.004) & 0.264 (0.003) & 0.258 (0.002) & 0.277 (0.003) \\
50 & 100 & 0.253 (0.002) & 0.247 (0.002) & 0.453 (0.004) & 0.254 (0.002) & 0.252 (0.002) & 0.261 (0.002) \\
\addlinespace
\multicolumn{8}{l}{Persistent level imbalance} \\
20 & 20 & 0.609 (0.005) & 0.283 (0.003) & 0.256 (0.002) & 0.339 (0.004) & 0.346 (0.004) & 0.354 (0.004) \\
20 & 100 & 0.612 (0.006) & 0.288 (0.003) & 0.253 (0.002) & 0.340 (0.004) & 0.354 (0.004) & 0.338 (0.004) \\
50 & 20 & 0.608 (0.005) & 0.261 (0.003) & 0.255 (0.002) & 0.309 (0.004) & 0.309 (0.003) & 0.326 (0.004) \\
50 & 100 & 0.595 (0.005) & 0.261 (0.003) & 0.247 (0.002) & 0.310 (0.003) & 0.314 (0.003) & 0.315 (0.004) \\
\addlinespace
\multicolumn{8}{l}{Heterogeneous trends} \\
20 & 20 & 0.714 (0.006) & 0.283 (0.003) & 1.154 (0.004) & 0.510 (0.005) & 0.354 (0.004) & 0.363 (0.004) \\
20 & 100 & 0.720 (0.006) & 0.288 (0.003) & 1.156 (0.004) & 0.515 (0.005) & 0.362 (0.004) & 0.348 (0.004) \\
50 & 20 & 0.717 (0.005) & 0.261 (0.003) & 1.151 (0.004) & 0.494 (0.005) & 0.316 (0.004) & 0.334 (0.004) \\
50 & 100 & 0.711 (0.005) & 0.261 (0.003) & 1.156 (0.004) & 0.502 (0.005) & 0.320 (0.004) & 0.321 (0.004) \\
\addlinespace
\multicolumn{8}{l}{Omitted trend loading} \\
20 & 20 & 0.266 (0.003) & 0.616 (0.004) & 0.618 (0.004) & 0.270 (0.003) & 0.265 (0.003) & 0.283 (0.003) \\
20 & 100 & 0.263 (0.002) & 0.620 (0.004) & 0.619 (0.004) & 0.264 (0.002) & 0.263 (0.002) & 0.274 (0.003) \\
50 & 20 & 0.263 (0.003) & 0.612 (0.004) & 0.615 (0.004) & 0.268 (0.003) & 0.261 (0.002) & 0.279 (0.003) \\
50 & 100 & 0.254 (0.002) & 0.619 (0.004) & 0.618 (0.004) & 0.254 (0.002) & 0.253 (0.002) & 0.261 (0.002) \\
\bottomrule
\end{tabular}
\caption{Root mean squared log-Euclidean errors for the realized untreated post-treatment outcome over 500 replications per setting, with Monte Carlo standard errors in parentheses. Regression uses the outcome model alone; uniform-time GSDID uses estimated unit weights and equal time weights.}
\label{tab:simulation}
\end{table}
\end{landscape}

In the first three settings, where the outcome model is correct, regression alone has smaller errors than AGSC. Under the omitted trend loading, however, the regression averages the donor loadings $b=\pm1$ to zero and misses the treated component $b_1f_{T_0+1}H_2$. Without perturbations, its metric error would be $b_1f_{T_0+1}=0.75^2=0.5625$, whereas GSC and AGSC would be exact: weights that reproduce the treated unit's pre-treatment outcomes balance both $a_j$ and $b_j$, which also makes the regression discrepancy zero. With perturbations, at $J=20$ and $T_0=100$, AGSC and GSC both have error $0.263$ and GSDID has $0.274$, compared with $0.620$ for regression alone. The unit weights thus let AGSC use information in the pre-treatment trajectory that the outcome model misses.

Under exact unit balance, AGSC matches GSC, whereas estimating time weights makes GSDID slightly less accurate than both GSC and uniform-time GSDID, for example $0.280$ compared with $0.263$ and $0.268$ at $J=20$ and $T_0=20$. This cost is small compared with the gains under level imbalance and heterogeneous trends. The smallest errors in this setting, between $0.247$ and $0.256$, are close to the floor.

\section{Russian mortality after the Soviet Union's collapse} \label{sec:ex}

The collapse of the Soviet Union in 1991 was followed by severe economic and social disruption in Russia and a substantial decline in life expectancy. Between 1990 and 1994, life expectancy fell from 63.8 to 57.6 years for men and from 74.4 to 71.0 years for women \citep{notz:98}. A single summary such as life expectancy cannot show at which ages mortality changed. We therefore take the age-at-death distribution as the outcome and examine how the change varies across ages.

We use annual period life tables from the \href{https://www.mortality.org}{Human Mortality Database}. For each country, year, and sex, the life-table death counts give the age-at-death distribution of a synthetic cohort that experiences that year's age-specific mortality rates throughout life. From the death counts at ages 0--99, we reconstruct a density on $[0,100]$ with \texttt{CreateDensity} in the \texttt{frechet} package \citep{chen:20}, and normalize it to integrate to one. All distributions therefore share the compact support $[0,100]$ on which the transport map of Section~\ref{sec:pre} is defined. Distances, Fr\'echet means, and transport use the $2$-Wasserstein geometry described there, with metric $d_{\mathcal W}$. Replication materials and data-access information are described in the Supplement.

Russia is the treated unit. The controls are the 16 countries with complete annual observations: Austria, Belgium, Denmark, Finland, France, Iceland, Ireland, Italy, Luxembourg, the Netherlands, Norway, Portugal, Spain, Sweden, Switzerland, and the United Kingdom. The primary analysis uses 1970--1990 as the pre-treatment period and 1992--1999 as the post-treatment period, omitting the transition year 1991. We fit GSDID separately for females and males, with unit weights from \eqref{eq:what}, time weights from \eqref{eq:lamhat}, and the counterfactual from \eqref{eq:gsdid}. The post-treatment outcome is Russia's Fr\'echet mean $Y^{(\oplus)}_{1,T_0+1:T}$ over 1992--1999, whose quantile function is the average of the annual quantile functions, and GSDID estimates its untreated counterpart. We compare GSDID with GSC, with GDID, which uses uniform unit and time weights, and with GDID (last), which uses uniform unit weights and places all time weight on the last pre-treatment year. The issue addressed by the last comparison is whether the estimated weights improve on simply using the most recent pre-treatment distribution as the baseline.

\begin{figure}[htbp]
\centering
\includegraphics[width=0.9\textwidth]{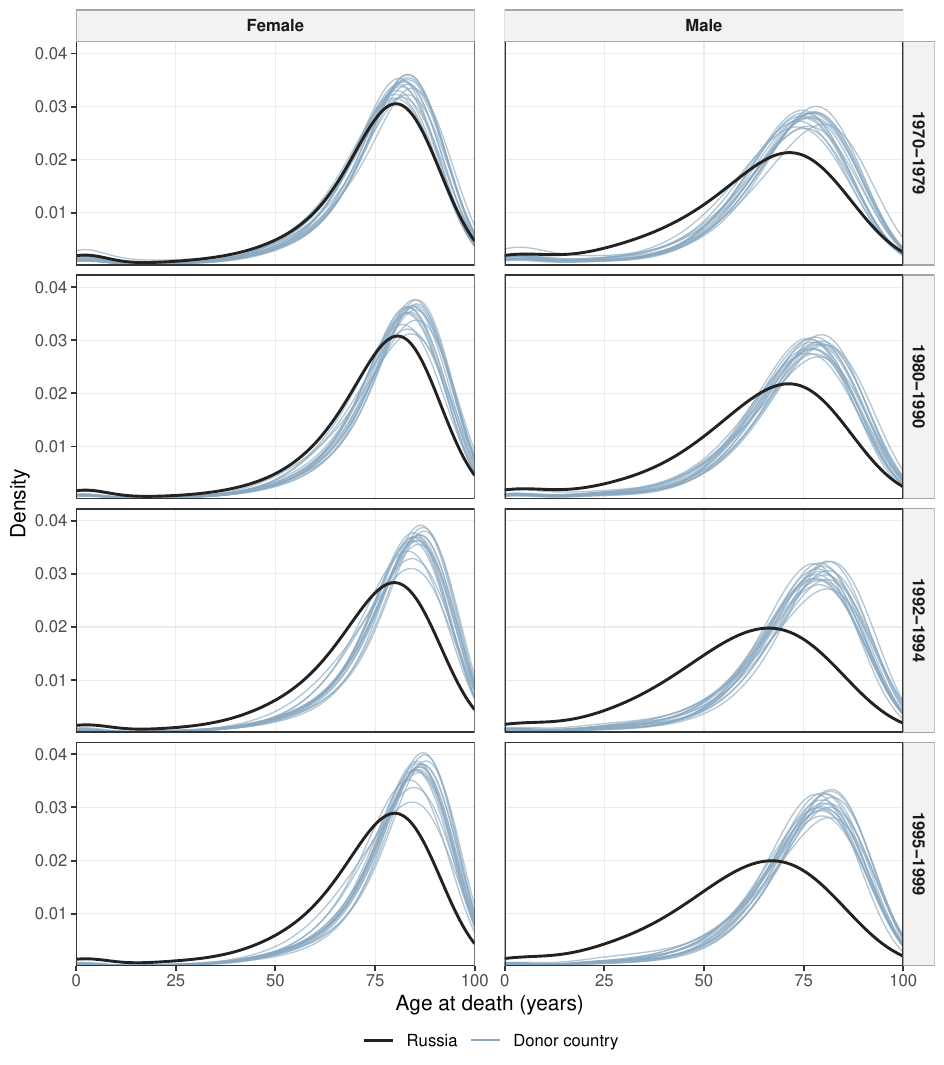}
\caption{Period life-table age-at-death distributions for Russia (black) and the 16 control countries (blue), separately for females (left) and males (right). Each curve is a kernel-smoothed density of the Wasserstein Fr\'echet mean of a country's annual distributions within the indicated period. The two upper rows precede the collapse of the Soviet Union; the two lower rows follow it.}
\label{fig:russia-data}
\end{figure}

Figure~\ref{fig:russia-data} shows, for each country, the Wasserstein Fr\'echet mean of its annual distributions within two periods before the collapse and two periods after it. Before 1991, Russia already has more deaths at younger adult ages and a lower old-age peak than the controls, particularly for males. After the collapse, Russia's distributions shift further toward younger ages, while the old-age peaks of the controls move to older ages. Because these differences predate the collapse, Russia's counterfactual should adjust for its initial mortality distribution.

\begin{figure}[htbp]
\centering
\includegraphics[width=\textwidth]{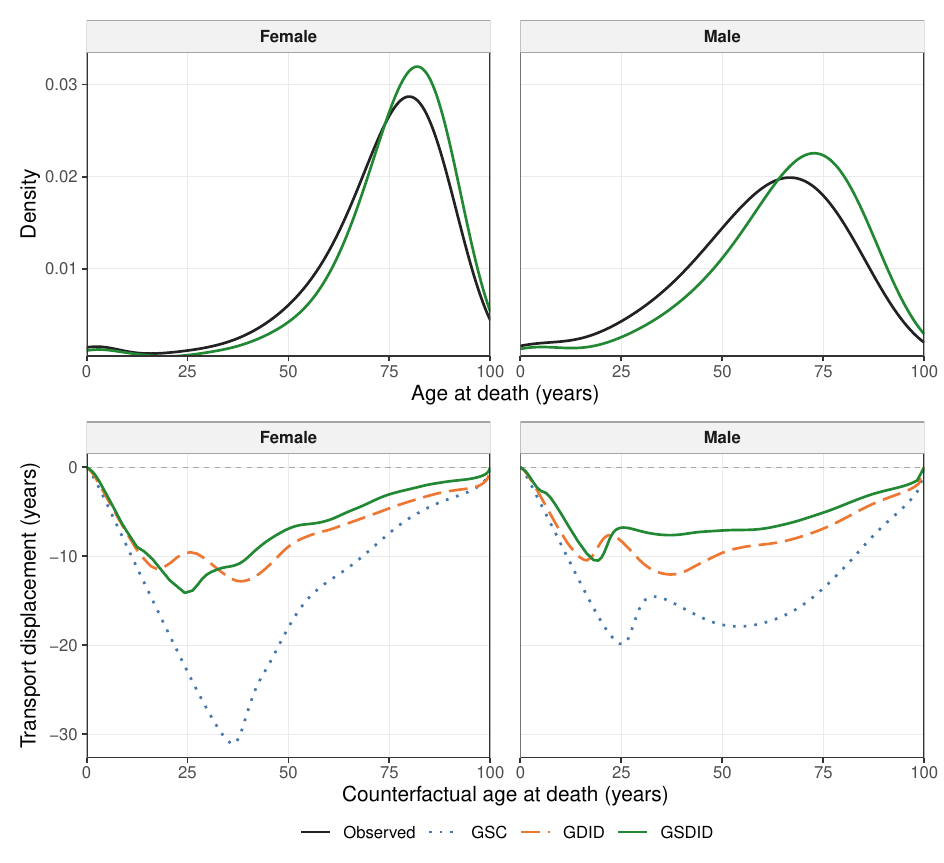}
\caption{Estimated post-collapse distributional changes over 1992--1999, for females (left) and males (right). Upper panels: kernel-smoothed densities of Russia's observed Fr\'echet mean (black) and its GSDID counterfactual (green). Lower panels: optimal transport displacements $\widehat T_k(a)-a$ against each method's counterfactual age for GSC (blue dotted), GDID with uniform unit and time weights (orange dashed), and GSDID (green solid). Negative values indicate younger observed ages at matched percentiles; gray dashed lines mark zero displacement.}
\label{fig:russia-gsdid}
\end{figure}

The upper panels of Figure~\ref{fig:russia-gsdid} compare Russia's observed post-treatment Fr\'echet mean with its GSDID counterfactual; these two distributions are the endpoints of the estimated effect geodesic defined in Section~\ref{sec:gsdid}. The fitted unit weights concentrate on Portugal together with Ireland for females and with Finland for males, and the time weights fall mainly on 1990 (Section~\ref{supp:mortality} of the Supplement). Relative to the counterfactual, the observed distribution has more mass at younger and middle adult ages and an earlier, lower old-age peak, especially for males. The Wasserstein distance between the two distributions, which measures the size of the estimated effect, is $3.82$ years for females and $5.77$ years for males. The observed-minus-counterfactual gaps in mean age at death are $-3.21$ years for females and $-5.52$ years for males, and the corresponding median gaps are $-2.58$ and $-6.04$ years. The estimated post-collapse deterioration is thus substantially greater for males.

To see how the change varies with age, let $F_{\mathrm{obs}}$ denote the distribution function of Russia's observed post-treatment Fr\'echet mean and $\widehat F_{\mathrm{cf},k}$ that of the counterfactual estimated by method $k\in\{\mathrm{GSC},\mathrm{GDID},\mathrm{GSDID}\}$. The optimal transport map $\widehat T_k(a)=F_{\mathrm{obs}}^{-1}\{\widehat F_{\mathrm{cf},k}(a)\}$ matches counterfactual age $a$ to the observed age at the same percentile, so the displacement $\widehat T_k(a)-a$ is the observed-minus-counterfactual difference in age at death at that percentile. The lower panels of Figure~\ref{fig:russia-gsdid} plot these displacements, each method using its own counterfactual as the reference distribution. For GSDID, the displacements at counterfactual ages 60 and 80 are $-5.94$ and $-2.46$ years for females and $-6.91$ and $-4.25$ years for males. A common location shift would give the same displacement at every age, so this variation indicates that the shape of the distribution changed as well. GSC, which does not adjust for Russia's pre-collapse mortality disadvantage, gives much larger displacements over most adult ages, whereas the GDID displacements are closer to those of GSDID. Figure~\ref{fig:mortality-quantile-gaps} in Section~\ref{supp:mortality} of the Supplement presents the same comparison as quantile gaps.

Fitting GSDID to each post-treatment year separately, with the year-specific time weights of Remark~\ref{rem:gsdid-extensions}, shows a sharp deterioration followed by partial recovery. The mean-age gaps are largest in 1994, at $-4.54$ years for females and $-8.04$ years for males. They narrow during the later 1990s but widen again by 1999, to $-3.70$ and $-6.30$ years, respectively. Because the gaps remain negative throughout, the later improvement did not bring Russia's mortality back to its estimated counterfactual. Figure~\ref{fig:mortality-annual-medians} in Section~\ref{supp:mortality} of the Supplement shows the corresponding trajectories of the median age at death.

Russia's untreated post-collapse distributions are not observed, so the post-treatment gaps cannot show which counterfactual is more accurate. We therefore assess the methods on pre-treatment years, when Russia was untreated. We hold out the blocks 1980--1984, 1985--1987, and 1988--1990 in turn and fit the unit weights on observations from 1970 through the year preceding each block. The time weights are fitted with the donor outcomes within the block, which play the role of the donor post-treatment outcomes in the main analysis. Each prediction is compared with Russia's observed Fr\'echet mean over the block by $d_{\mathcal W}$. Table~\ref{tab:mortality-validation} reports these held-out errors. GSDID improves substantially on GSC in all six sex--period comparisons and on GDID in five. The exception is male mortality in 1985--1987, where the GSDID error is $2.04$ years, compared with $1.30$ for GDID. These years fall within the 1985--1988 anti-alcohol campaign, and Russian male mortality improved more during them than GSDID predicts (Figure~\ref{fig:mortality-annual-medians}). GDID (last) performs similarly to GSDID, with smaller errors in three of the six comparisons. The three methods that adjust for Russia's own pre-treatment distribution have errors between $0.40$ and $3.47$ years, compared with $4.26$ to $8.20$ years for GSC. These comparisons support accounting for pre-existing mortality differences when constructing Russia's counterfactual.

\begin{table}[htbp]
\centering
\caption{Held-out pre-treatment Wasserstein errors in years. Each evaluation block uses a training window beginning in 1970 and ending immediately before that block. GDID uses uniform unit and time weights; GDID (last) uses uniform unit weights and places all time weight on the last training year. All methods use contemporaneous donor outcomes in the evaluation block.}
\label{tab:mortality-validation}
\medskip

\begin{tabular}{llrrrr}
\toprule
Sex & Held-out years & GSC & GDID & GSDID & GDID (last) \\
\midrule
Female & 1980--1984 & 4.26 & 2.50 & 0.98 & 0.61 \\
Female & 1985--1987 & 4.32 & 1.60 & 0.40 & 0.86 \\
Female & 1988--1990 & 4.40 & 1.38 & 0.58 & 0.41 \\
\addlinespace
Male & 1980--1984 & 8.20 & 3.47 & 1.02 & 0.73 \\
Male & 1985--1987 & 6.59 & 1.30 & 2.04 & 2.20 \\
Male & 1988--1990 & 7.15 & 1.41 & 1.09 & 1.23 \\
\bottomrule
\end{tabular}

\end{table}

The estimated gaps change little under alternative donor pools, pre- and post-treatment windows, and upper age cutoffs, as Section~\ref{supp:mortality} of the Supplement shows. Although the unit weights concentrate on two donors for each sex, omitting each donor in turn and refitting all weights gives GSDID Wasserstein gaps of $3.82$ to $4.00$ years for females and $5.62$ to $5.88$ years for males. In the descriptive placebo comparison of Remark~\ref{rem:placebo}, which assigns treatment to each country in turn, Russia has the largest post-treatment Wasserstein gap of the 17 countries for both sexes.

Interpreting the gaps as effects of the collapse requires an identifying condition such as geodesic parallel trends (Assumption~\ref{asm:gsdid-pt}): transporting Russia's weighted pre-treatment distribution by the change among the weighted controls must yield its untreated post-treatment distribution. Mortality changes that followed the end of the anti-alcohol campaign were specific to Russia \citep{BhGaMi13}, so the controls do not capture them. The estimated gaps therefore measure the post-collapse discrepancy without separating the effects of the economic transition from those of the campaign's reversal.

\section{Conclusion} \label{sec:conclusion}

AGSC and GSDID correct imperfect synthetic control fit for outcomes that cannot be added or subtracted, by replacing additive adjustments with geodesic transport. The identification results and prediction-error bounds show when a transported regression discrepancy or a transported change among weighted controls recovers the untreated counterfactual, and how approximation, perturbation, and estimation errors affect the prediction. In the simulations, both corrections substantially reduced the error of GSC under level imbalance and heterogeneous trends. In the mortality application, GSDID showed how the post-collapse change in Russia varied across ages, which a scalar summary such as life expectancy would not reveal.

The choice of geometry affects the identifying restriction as well as the prediction rule. The metric determines how controls are matched and how outcomes are averaged, and the transport map determines what counts as the same change in two units. Analyses under several substantively plausible metrics and transport maps would complement sensitivity analyses over donors and calendar windows by showing which features of an estimated effect do not depend on these choices. Relating any differences in the conclusions to the underlying geometric assumptions would clarify their economic interpretation.

Within a chosen geometry, the simulations show that the value of a correction depends on how much imbalance remains and how accurately the correction can be learned. AGSC and GSDID gained most under level imbalance and heterogeneous trends, whereas estimating time weights added variability under exact unit balance. This suggests letting the data determine the strength of the correction. For AGSC, one could predict with a point on the geodesic from the GSC prediction to the AGSC prediction and choose its position by prediction accuracy on held-out pre-treatment periods. Every point on this geodesic lies in the outcome space, so the outcome constraints continue to hold. A future theory for this construction would relate the chosen strength to the trade-off between remaining mismatch and estimation error.

Uncertainty quantification must distinguish estimating the latent untreated outcome from predicting its realized value. The perturbation terms $\rho_t$ in Theorem~\ref{thm:AGSC-asy} and $\rho_{J,T_0}$ in Theorem~\ref{thm:GSDID-asy} include the distance between the realized untreated outcome and its latent counterpart, which is neither affected by the accuracy of the estimated weights nor regression adjustment. In the simulations, this component alone contributes a root mean squared error of $0.245$ for every $J$ and $T_0$. Prediction regions for the realized counterfactual should therefore account jointly for post-treatment outcome variation, temporal dependence, and estimation of the adjustment. In future research focusing on the special case of  distributional outcomes, simultaneous bands for counterfactual quantiles could be carried over to quantile gaps and transport displacements, supporting joint statements about where the distribution changes and by how much.

\newpage

\appendix

\section{Mathematical appendix}

\subsection{Proof of Theorem \ref{thm:gsdid-id}} \label{app:thm1}

For each $t=1,\ldots,T_0$, let
\[
q_t(w)=d(g(U_1,V_t),g^{(w)}(U_{2:J+1},V_t)),\qquad q_t^*=\inf_{w\in\Delta^{J-1}}q_t(w).
\]
Since squaring is strictly increasing on the nonnegative real line,
$W_t^*$ is also the set of minimizers of $q_t^2(w)$. Assumption \ref{asm:exist} guarantees $\bigcap_{t=1}^{T_0}W_t^*\neq\varnothing$. Note that for any
$w^0\in\bigcap_{t=1}^{T_0}W_t^*$, we have
\[
\sum_{t=1}^{T_0}q_t^2(w^0)=\sum_{t=1}^{T_0}(q_t^*)^2.
\]
On the other hand, for every $w\in\Delta^{J-1}$, it holds
\[
\sum_{t=1}^{T_0}q_t^2(w)\geq \sum_{t=1}^{T_0}(q_t^*)^2.
\]
Combining these results,
\[
\argmin_{w\in\Delta^{J-1}}
\sum_{t=1}^{T_0}q_t^2(w)
=
\bigcap_{t=1}^{T_0}W_t^*,
\]
which implies
\begin{equation} \label{pf:w*}
w^*\in\bigcap_{t=1}^{T_0}W_t^*.
\end{equation}

Similarly, for $j=2,\ldots,J+1$, define
\[
r_j(\lambda)=d(g^{(\oplus)}(U_j,V_{T_0+1:T}),g^{(\lambda)}(U_j,V_{1:T_0})),\qquad r_j^*=\inf_{\lambda\in\Delta^{T_0-1}}r_j(\lambda).
\]
Again Assumption \ref{asm:exist} guarantees $\bigcap_{j=2}^{J+1}\Lambda_j^*\neq\varnothing$. Thus, the same argument yields
\[
\argmin_{\lambda\in\Delta^{T_0-1}}\sum_{j=2}^{J+1}r_j^2(\lambda)=\bigcap_{j=2}^{J+1}\Lambda_j^*,
\]
which implies
\begin{equation} \label{pf:l*}
\lambda^*\in\bigcap_{j=2}^{J+1}\Lambda_j^*.
\end{equation}

We now consider the two identification routes separately. First, suppose that Assumption \ref{asm:gsdid-sc} holds. From \eqref{pf:w*} and \eqref{pf:l*}, Assumption \ref{asm:gsdid-sc} implies $w^*\in W_{\lambda^*}^*\cap W_\oplus^*$, and thus
\[\begin{aligned}
g^{(w^*,\lambda^*)}(U_{2:J+1},V_{1:T_0})&=g^{(\lambda^*)}(U_1,V_{1:T_0}),\\
g^{(w^*,\oplus)}(U_{2:J+1},V_{T_0+1:T})&=g^{(\oplus)}(U_1,V_{T_0+1:T}).
\end{aligned}\]
Substituting these equalities into the definition of the population GSDID counterfactual yields
\[
Y^{(\mathrm{GSDID})}_{1,T_0+1:T}=\Gamma_{g^{(\lambda^*)}(U_1,V_{1:T_0}),g^{(\oplus)}(U_1,V_{T_0+1:T})}(g^{(\lambda^*)}(U_1,V_{1:T_0}))=g^{(\oplus)}(U_1,V_{T_0+1:T}),
\]
where the second equality follows from Assumption \ref{asm:trans}.

Second, suppose instead that Assumption \ref{asm:gsdid-pt} holds. From \eqref{pf:w*} and \eqref{pf:l*}, Assumption \ref{asm:gsdid-pt} directly implies
\[\begin{aligned}
Y^{(\mathrm{GSDID})}_{1,T_0+1:T}&=\Gamma_{g^{(w^*,\lambda^*)}(U_{2:J+1},V_{1:T_0}),g^{(w^*,\oplus)}(U_{2:J+1},V_{T_0+1:T})}(g^{(\lambda^*)}(U_1,V_{1:T_0}))\\
&=g^{(\oplus)}(U_1,V_{T_0+1:T}).
\end{aligned}\]

Finally, note that $g^{(\oplus)}(U_1,V_{T_0+1:T})=Y^{(\oplus)}_{1,T_0+1:T}(N)$ under the model \eqref{eq:gsdid-model}. Therefore, under either Assumption \ref{asm:gsdid-sc} or \ref{asm:gsdid-pt}, we obtain the conclusion,
\[
Y^{(\mathrm{GSDID})}_{1,T_0+1:T}=Y^{(\oplus)}_{1,T_0+1:T}(N).
\]

\subsection{Proof of Theorem \ref{thm:AGSC-asy}}

We first show that
\begin{equation} \label{pf:d}
d_1(\hat w,W^*)=o_p(1).
\end{equation}
For any $\varepsilon>0$, define $\eta_\varepsilon = \inf_{d_1(w,W^*)\geq\varepsilon}Q^*(w)-\inf_{w\in\Delta^{J-1}}Q^*(w)$.
By Assumption \ref{asm:AGSC-asy1}, we have $\eta_\varepsilon>0$ and
\[
\sup_{w\in\Delta^{J-1}}|\hat Q(w)-Q^*(w)|=o_p(1).
\]
Thus, with probability approaching one,
\[
\sup_{w\in\Delta^{J-1}}|\hat Q(w)-Q^*(w)|<\frac{\eta_\varepsilon}{3}.
\]
On this event, for any $w$ such that
$d_1(w,W^*)\geq\varepsilon$ and any $w^0\in W^*$, it holds
\[
\hat Q(w)>Q^*(w)-\frac{\eta_\varepsilon}{3}\geq Q^*(w^0)+\frac{2\eta_\varepsilon}{3}>\hat Q(w^0).
\]
Since $\hat w$ minimizes $\hat Q$, it follows that
$d_1(\hat w,W^*)<\varepsilon$. Since $\varepsilon>0$ is arbitrary, we obtain \eqref{pf:d}.

Choose $w^\dagger\in W^*$ such that
\[
\|\hat w-w^\dagger\|_1=d_1(\hat w,W^*)=o_p(1),
\]
where the second equality follows from \eqref{pf:d}. To simplify notation, let
\begin{align*}
\hat M_t&=\hat M_t(\hat w),\qquad M_t=M_t(\hat w),\qquad M_t^\dagger=M_t(w^\dagger),\\
\hat G_t^{\,\hat w}&=\hat G_t(\hat w),\qquad \hat G_t^{\,\dagger}=\hat G_t(w^\dagger),\qquad G_t^{\,\dagger}=G_t(w^\dagger).
\end{align*}
Then the triangle inequality implies
\begin{equation} \label{pf:decomp}
d(\hat Y^{(\mathrm{AGSC})}_{1,t},Y_{1,t}(N))\leq D_{1,t}+D_{2,t}+D_{3,t}+D_{4,t}+D_{5,t},
\end{equation}
where
\[\begin{aligned}
D_{1,t}&=d(\Gamma_{\hat M_t,\hat M_{1,t}}(\hat G_t^{\,\hat w}),\Gamma_{M_t,M_{1,t}}(\hat G_t^{\,\hat w})),\\
D_{2,t}&=d(\Gamma_{M_t,M_{1,t}}(\hat G_t^{\,\hat w}),\Gamma_{M_t^\dagger,M_{1,t}}(\hat G_t^{\,\dagger})),\\
D_{3,t}&=d(\Gamma_{M_t^\dagger,M_{1,t}}(\hat G_t^{\,\dagger}),\Gamma_{M_t^\dagger,M_{1,t}}(G_t^{\,\dagger})),\\
D_{4,t}&=d(A_t(w^\dagger),g_t(U_1)),\\
D_{5,t}&=d(g_t(U_1),Y_{1,t}(N)).
\end{aligned}\]

We bound these terms in turn. Assumptions \ref{asm:AGSC-asy2} and \ref{asm:AGSC-asy3} guarantee
\[
D_{1,t}=O_p(r_{T_0}).
\]
For $D_{2,t}$, the triangle inequality yields
\[
D_{2,t}\leq d(\Gamma_{M_t,M_{1,t}}(\hat G_t^{\,\hat w}),\Gamma_{M_t,M_{1,t}}(\hat G_t^{\,\dagger}))+d(\Gamma_{M_t,M_{1,t}}(\hat G_t^{\,\dagger}), \Gamma_{M_t^\dagger,M_{1,t}}(\hat G_t^{\,\dagger})).
\]
Thus, Assumptions \ref{asm:AGSC-asy1}--\ref{asm:AGSC-asy3} imply
\[
D_{2,t}=O_p(\|\hat w-w^\dagger\|_1^\kappa)=o_p(1).
\]
For $D_{3,t}$, Assumption \ref{asm:AGSC-asy2} gives
\[
D_{3,t}\leq C_1 d(\hat G_t(w^\dagger),G_t(w^\dagger))\leq C_1\sup_{w\in W^*}d(\hat G_t(w),G_t(w)).
\]
Combining this with the definitions of $D_{5,t}$ and $\rho_t$, we have
\[
D_{3,t}+D_{5,t}\leq C\rho_t
\]
for some $C>0$. For $D_{4,t}$, the definition of $B_{A,t}$ yields
\[
D_{4,t}\leq B_{A,t}.
\]
Therefore, substituting these bounds into \eqref{pf:decomp}, we obtain
\begin{equation} \label{pf:concl}
d(\hat Y^{(\mathrm{AGSC})}_{1,t},Y_{1,t}(N))\leq B_{A,t}+C\rho_t+O_p(r_{T_0})+o_p(1),
\end{equation}
which proves the result.

\subsection{Proof of Corollary \ref{cor:AGSC}}
The conclusion follows directly from \eqref{pf:concl} under the conditions of the corollary.

\subsection{Proof of Theorem \ref{thm:GSDID-asy}}

Pick any $\varepsilon_w>0$ and $\varepsilon_\lambda>0$. By the definitions of
$a_{J,T_0}$ and $b_{J,T_0}$, there exist
$w^\dagger\in W^*_{J,T_0}$ and
$\lambda^\dagger\in\Lambda^*_{J,T_0}$ such that
\begin{equation} \label{pf:tag}
\|\hat w-w^\dagger\|_1\leq a_{J,T_0}+\varepsilon_w,\qquad \|\hat\lambda-\lambda^\dagger\|_1\leq b_{J,T_0}+\varepsilon_\lambda.
\end{equation}
The triangle inequality implies
\begin{equation} \label{pf:gsdid-decomp}
d(\hat Y^{(\mathrm{GSDID})}_{1,T_0+1:T},Y^{(\oplus)}_{1,T_0+1:T}(N))\leq D_{1,J,T_0}+D_{2,J,T_0}+D_{3,J,T_0},
\end{equation}
where
\begin{align*}
D_{1,J,T_0}&=d(\hat Y^{(\mathrm{GSDID})}_{1,T_0+1:T},\Psi(\hat w,\hat\lambda)),\quad D_{2,J,T_0}=d(\Psi(\hat w,\hat\lambda),\Psi(w^\dagger,\lambda^\dagger)),\\
D_{3,J,T_0}&=d(\Psi(w^\dagger,\lambda^\dagger),Y^{(\oplus)}_{1,T_0+1:T}(N)).
\end{align*}

First, we bound $D_{1,J,T_0}$. By the definitions of $\hat\Psi$ and
$\Psi$,
\[
D_{1,J,T_0}=d(\Gamma_{\hat G^{(\hat w,\hat\lambda)},\hat G^{(\hat w,\oplus)}}(\hat G_1^{(\hat\lambda)}),\Gamma_{G^{(\hat w,\hat\lambda)},G^{(\hat w,\oplus)}}(G_1^{(\hat\lambda)})).
\]
Assumption \ref{asm:AGSC-asy2} implies
\[D_{1,J,T_0}\leq C_1 d(\hat G_1^{(\hat\lambda)},G_1^{(\hat\lambda)})+C_2 d(\hat G^{(\hat w,\hat\lambda)},G^{(\hat w,\hat\lambda)})+C_2 d(\hat G^{(\hat w,\oplus)},G^{(\hat w,\oplus)}),\]
so the definition of $\rho_{J,T_0}$ yields
\[
D_{1,J,T_0}\leq C\rho_{J,T_0}
\]
for some $C>0$.

Next, we bound $D_{2,J,T_0}$. By the definition of $\Psi$ and the
triangle inequality,
\[\begin{aligned}
D_{2,J,T_0}&\leq d(\Gamma_{G^{(\hat w,\hat\lambda)},G^{(\hat w,\oplus)}}(G_1^{(\hat\lambda)}),\Gamma_{G^{(\hat w,\hat\lambda)},G^{(\hat w,\oplus)}}(G_1^{(\lambda^\dagger)}))\\
&\quad+d(\Gamma_{G^{(\hat w,\hat\lambda)},G^{(\hat w,\oplus)}}(G_1^{(\lambda^\dagger)}),\Gamma_{G^{(w^\dagger,\lambda^\dagger)},G^{(w^\dagger,\oplus)}}(G_1^{(\lambda^\dagger)})).
\end{aligned}\]
Assumptions \ref{asm:AGSC-asy2} and \ref{asm:GSDID-asy} imply
\begin{align*}
D_{2,J,T_0}&\leq C d\left\{G_1^{(\hat\lambda)},G_1^{(\lambda^\dagger)}\right\}+C d\left\{G^{(\hat w,\hat\lambda)},G^{(w^\dagger,\lambda^\dagger)}\right\}+C d\left\{G^{(\hat w,\oplus)},G^{(w^\dagger,\oplus)}\right\}\\
&\leq C\left\{\|\hat w-w^\dagger\|_1^\kappa+\|\hat\lambda-\lambda^\dagger\|_1^\kappa\right\}\\
&\leq  C\left\{(a_{J,T_0}+\varepsilon_w)^\kappa+(b_{J,T_0}+\varepsilon_\lambda)^\kappa\right\},
\end{align*}
where the last inequality follows from \eqref{pf:tag}.

Finally, we bound $D_{3,J,T_0}$. Note that
\[
D_{3,J,T_0}\leq d(\Psi(w^\dagger,\lambda^\dagger),G_1^{(\oplus)})+d(G_1^{(\oplus)},Y^{(\oplus)}_{1,T_0+1:T}(N)).
\]
Since $(w^\dagger,\lambda^\dagger)\in W^*_{J,T_0}\times\Lambda^*_{J,T_0}$, the first term is bounded by $B_{J,T_0}$, while the second term is bounded by $\rho_{J,T_0}$. Thus, we have
\[
D_{3,J,T_0}\leq B_{J,T_0}+\rho_{J,T_0}.
\]

Combining these results with \eqref{pf:gsdid-decomp}, we obtain
\[
d(\hat Y^{(\mathrm{GSDID})}_{1,T_0+1:T},Y^{(\oplus)}_{1,T_0+1:T}(N))\leq B_{J,T_0}+C\rho_{J,T_0}+C\left\{(a_{J,T_0}+\varepsilon_w)^\kappa+(b_{J,T_0}+\varepsilon_\lambda)^\kappa\right\}.
\]
Since $\varepsilon_w$ and $\varepsilon_\lambda$ are arbitrary, we obtain the conclusion.

\subsection{Proof of Corollary \ref{cor:GSDID-asy}}

Under either Assumption \ref{asm:gsdid-sc} or Assumption \ref{asm:gsdid-pt}, we have $B_{J,T_0}=0$. The conclusion then follows directly from Theorem \ref{thm:GSDID-asy} under the conditions of the corollary.

\bigskip
\noindent\textbf{Acknowledgments.} This paper is based on the ET Lecture delivered at the 2026 SETA conference in Tokyo, Japan. We would like to thank the Editors (Patrik Guggenberger, Liangjun Su, and Yixiao Sun) for their support and the conference participants for many useful comments and suggestions.

\medskip
\noindent\textbf{Funding.} D.K. was supported in part by JSPS KAKENHI Grant Number 26K00323. H.G.M. was partially supported by NSF grant DMS-2310450.

\medskip
\noindent\textbf{Competing interests.} The authors declare none.

\bibliographystyle{apalike}
\bibliography{collection}

\clearpage
\begin{center}
\bfseries SUPPLEMENTARY MATERIAL
\end{center}
\setcounter{section}{0}
\setcounter{figure}{0}
\setcounter{table}{0}
\renewcommand{\thesection}{S.\arabic{section}}
\renewcommand{\thefigure}{S\arabic{figure}}
\renewcommand{\thetable}{S\arabic{table}}
\renewcommand{\theHsection}{supp.\arabic{section}}
\renewcommand{\theHfigure}{supp.\arabic{figure}}
\renewcommand{\theHtable}{supp.\arabic{table}}

\noindent\textbf{Replication materials.} Code for the simulations and empirical analysis, together with instructions for obtaining the Human Mortality Database data, are available at \href{https://github.com/yidongzhou/gsdid}{\nolinkurl{https://github.com/yidongzhou/gsdid}}.

\section{\texorpdfstring{Additional mortality analyses}{Additional mortality analyses}}\label{supp:mortality}

In the primary fit for 1992--1999, the female unit weights are $0.478$ for Ireland and $0.522$ for Portugal, and all time weight falls on 1990. The male unit weights are $0.190$ for Finland and $0.810$ for Portugal, with time weights $0.139$ on 1989 and $0.861$ on 1990. All other weights are zero up to numerical tolerance. The temporal adjustment therefore relies mainly on the most recent pre-treatment distributions.

\begin{figure}[htbp]
\centering
\includegraphics[width=\textwidth]{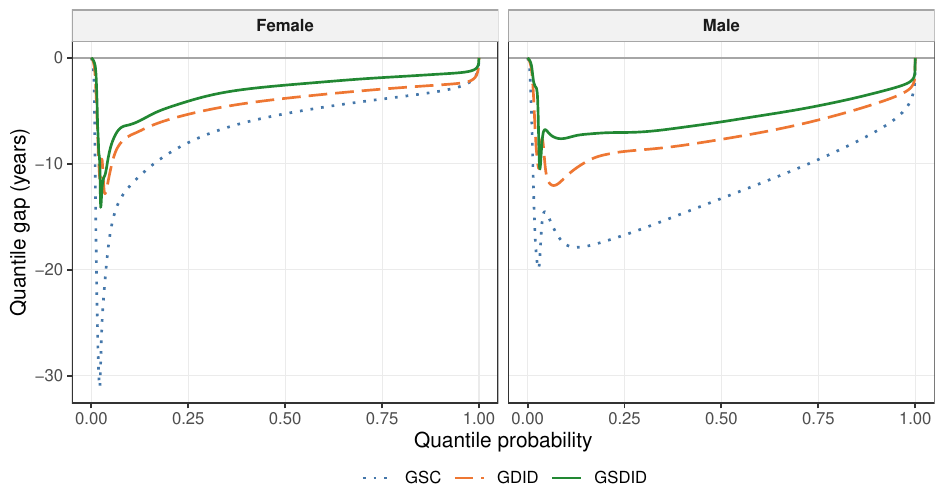}
\caption{Observed-minus-counterfactual quantile differences over 1992--1999 for GSC (blue dotted), GDID with uniform unit and time weights (orange dashed), and GSDID (green solid), separately for females (left) and males (right). Negative values indicate younger observed ages at death at the same percentile.}
\label{fig:mortality-quantile-gaps}
\end{figure}

Figure~\ref{fig:mortality-quantile-gaps} presents the post-treatment comparison of Figure~\ref{fig:russia-gsdid} as quantile gaps. Recall from Section~\ref{sec:ex} that $F_{\mathrm{obs}}$ and $\widehat F_{\mathrm{cf},k}$ are the distribution functions of Russia's observed post-treatment Fr\'echet mean and of its counterfactual under method $k$. The quantile gap at probability $p$ is $F_{\mathrm{obs}}^{-1}(p)-\widehat F_{\mathrm{cf},k}^{-1}(p)$, which equals the transport displacement $\widehat T_k(a)-a$ at counterfactual age $a=\widehat F_{\mathrm{cf},k}^{-1}(p)$. The two displays therefore show the same contrast, but indexing by $p$ places GSC, GDID, and GSDID on a common axis. For GSDID, the gaps at the first and third quartiles are $-4.09$ and $-1.87$ years for females and $-7.04$ and $-4.52$ years for males.

\begin{figure}[htbp]
\centering
\includegraphics[width=\textwidth]{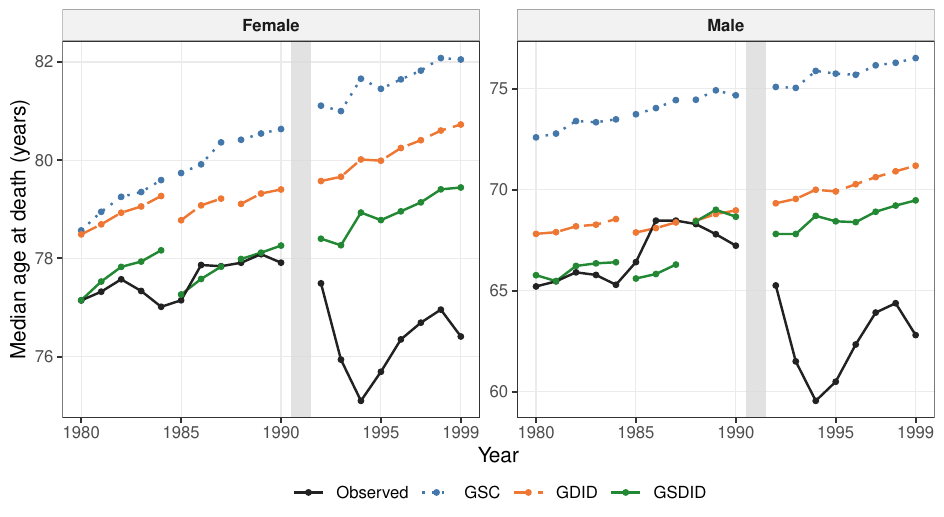}
\caption{Observed and predicted annual median ages at death for females (left) and males (right). Curves before 1991 show held-out pre-treatment comparisons; curves after 1991 show post-treatment estimates. Predictions use contemporaneous donor outcomes, with GSDID time weights refitted for each evaluation year. Pre-treatment prediction lines break when the training window changes. The shaded band marks the omitted transition year 1991.}
\label{fig:mortality-annual-medians}
\end{figure}

Figure~\ref{fig:mortality-annual-medians} compares Russia's observed annual median ages at death with those predicted by GSC, GDID, and GSDID, using the year-specific time weights of Remark~\ref{rem:gsdid-extensions}. After 1991, the observed medians fall sharply in 1993--1994 and recover partially later in the decade. Before 1991, the held-out GSC predictions show a persistent level mismatch, with predicted medians above the observed ones throughout, especially for males. GSDID tracks Russia's medians more closely but does not fully reproduce the improvement in male mortality during 1985--1987, the period of the anti-alcohol campaign discussed in Section~\ref{sec:ex}.

\begin{figure}[htbp]
\centering
\includegraphics[width=\textwidth]{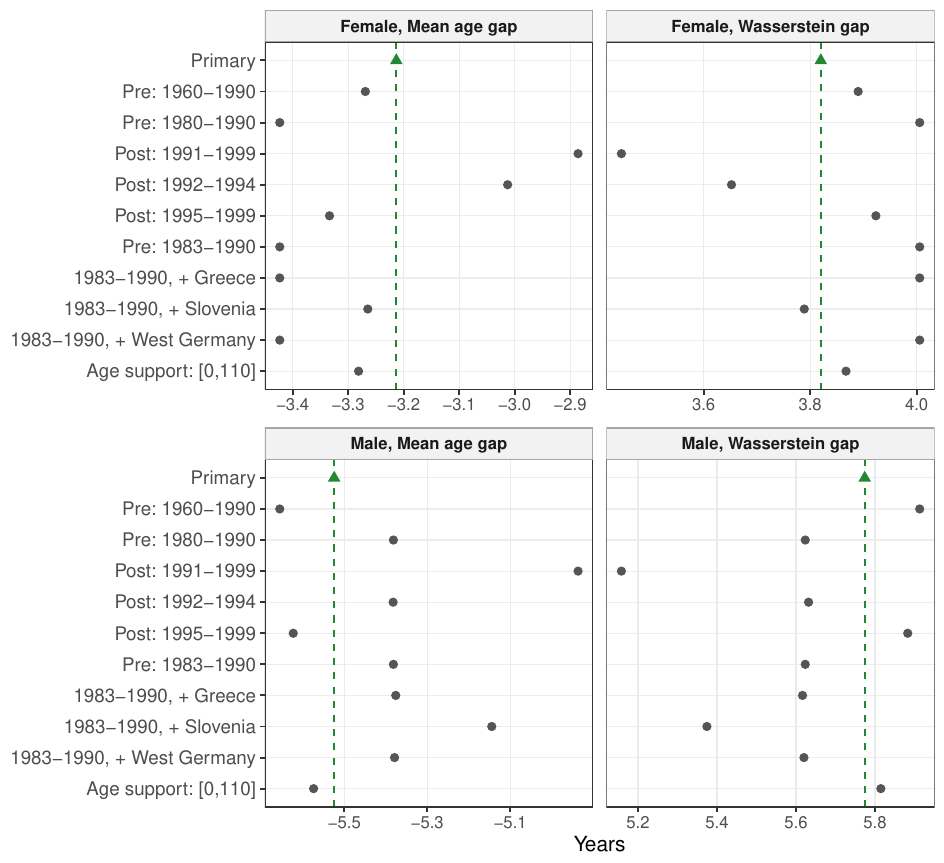}
\caption{Sensitivity of the GSDID post-treatment gaps to the calendar windows, donor pool, and upper age cutoff. Mean-age gaps are observed minus estimated untreated values; Wasserstein gaps are unsigned. Green triangles and dashed lines mark the primary specification, which uses 1970--1990 as the pre-treatment period, 1992--1999 as the post-treatment period, 16 donors, and ages 0--99. Gray circles mark alternatives; axis scales vary by panel. Added-donor comparisons share the 1983--1990 pre-treatment window. The specification with age support $[0,110]$ uses ages 0--109.}
\label{fig:mortality-sensitivity}
\end{figure}

Figure~\ref{fig:mortality-sensitivity} reports GSDID mean-age and Wasserstein gaps under alternative specifications. We start the pre-treatment window in 1960 or 1980 instead of 1970, include 1991 in the post-treatment window, and consider 1992--1994 and 1995--1999 separately. Changing the post-treatment window changes the target as well as its estimated counterfactual. To compare donor pools over the same calendar window, we use 1983--1990 as the pre-treatment period and add Greece, Slovenia, or West Germany separately to the primary pool. Greece and Slovenia lack life tables for the full 1970--1990 period, and West Germany is represented by its own HMD life tables. Every specification gives negative mean-age gaps, between $-3.42$ and $-2.89$ years for females and between $-5.66$ and $-4.94$ years for males.

\begin{figure}[htbp]
\centering
\includegraphics[width=\textwidth]{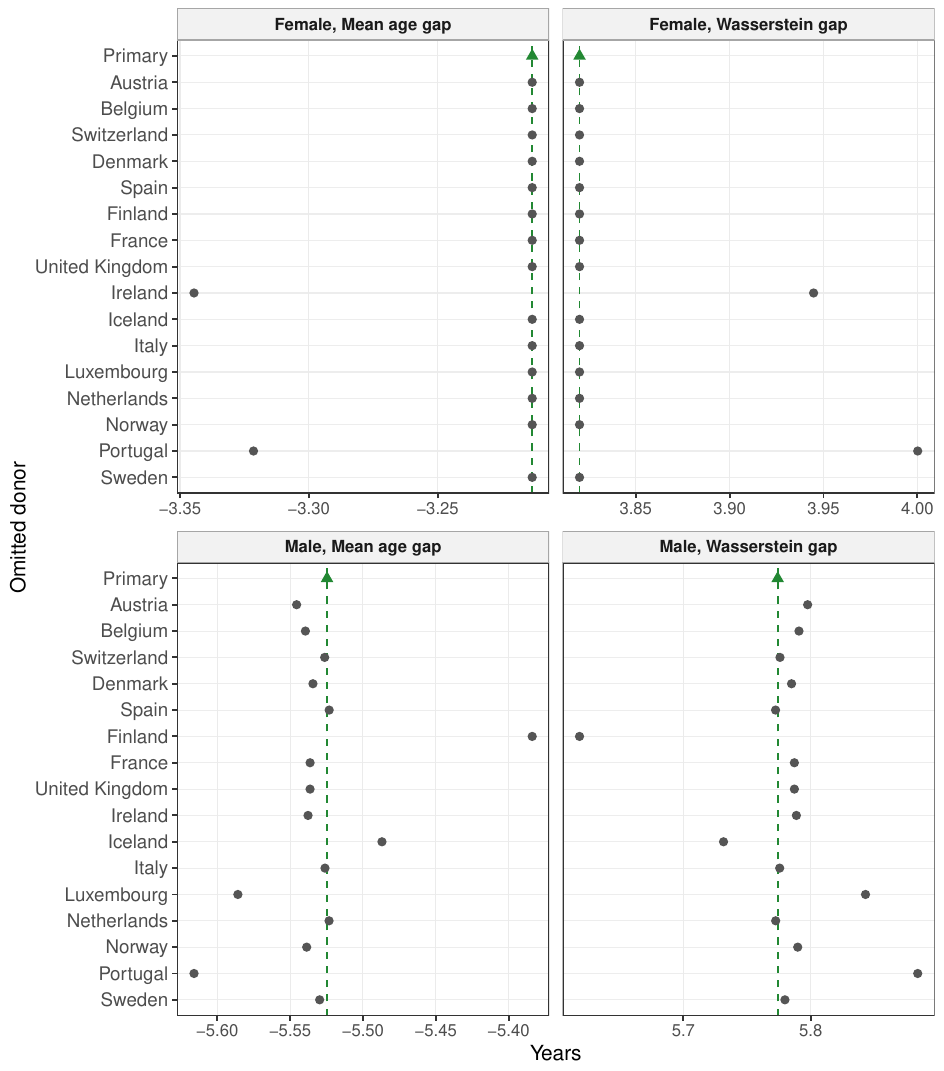}
\caption{GSDID mean-age and Wasserstein gaps after omitting each donor and refitting unit and time weights. Green triangles and dashed lines mark the primary specification; gray circles mark donor omissions. Axis scales vary by panel. The pre-treatment and post-treatment windows remain 1970--1990 and 1992--1999, respectively.}
\label{fig:mortality-loo}
\end{figure}

The upper age cutoff has little effect. At the primary cutoff, the omitted life-table mass at ages 100 and above is at most $3.45\%$ for females and $1.05\%$ for males across the 17 countries and the years 1970--1999. Extending the age range to 0--109 leaves only the open interval 110+ omitted, with maximum mass $0.116\%$ and $0.009\%$, respectively. This extension changes the GSDID Wasserstein gap from $3.82$ to $3.87$ years for females and from $5.77$ to $5.81$ years for males, and the mean-age gaps from $-3.21$ to $-3.28$ years and from $-5.52$ to $-5.57$ years. Figure~\ref{fig:mortality-loo} shows the gaps after omitting each donor in turn and refitting all weights. They change little even though the primary unit weights concentrate on two donors for each sex.

For the placebo comparison of Remark~\ref{rem:placebo}, we assign treatment in turn to each of the 16 control countries and fit GSDID with the other 16 countries, including Russia, as controls. For both sexes, Russia has the largest post-treatment Wasserstein gap among the 17 assignments, so its upper-tail rank fraction is $1/17\approx0.059$. The collapse was not assigned by a mechanism that makes Russia exchangeable with the control countries, so we report this fraction as a descriptive comparison rather than a permutation $p$-value.

\end{document}